\documentclass[lettersize,journal]{IEEEtran}

\usepackage{amsmath,amsfonts,amssymb}
\usepackage{array}
\usepackage{booktabs}
\usepackage{graphicx}
\usepackage{url}
\usepackage{cite}

\newtheorem{proposition}{Proposition}

\begin{document}

\title{The Cost of Per-Group Thresholds for Prompt-Injection Detectors When the Attacker Chooses the Group}

\author{Yusuf~Khalid~Shire and Sang-Chul~Kim%
\thanks{Yusuf Khalid Shire and Sang-Chul Kim are with the School of Computer Science, Kookmin
University, Seoul 02707, Republic of Korea.\\
E-mail: khalidshire@kookmin.ac.kr, sckim7@kookmin.ac.kr}%
\thanks{Corresponding authors: Yusuf Khalid Shire (khalidshire@kookmin.ac.kr); Sang-Chul Kim
(sckim7@kookmin.ac.kr).}}

\markboth{Preprint, December 2026}%
{The Cost of Per-Group Thresholds for Prompt-Injection Detectors}

\maketitle

\begin{abstract}
A prompt-injection detector can keep a fixed false-positive rate if its threshold is re-set on a stored reference of benign text. One global threshold spends this false-positive budget unevenly across benign groups, such as input channels and text formats. We found no earlier measurement of how much detection one threshold per group costs when the attacker chooses the group. We report it for seven public classifiers and one generative guard on published attacks. The preregistered main study missed its target: each criterion held for one of three primary detectors and needed two. First, in two tests registered later, per-format thresholds cost three of seven classifiers 29 to 48 percentage points of detection when the attacker picks the format; one classifier gains 7 in one test. The guard loses 42 and 18 (exploratory). Second, such a loss needs a group that the global threshold flags above the target rate (over-flags) and where the attack works. Third, in exploratory runs, thresholds per deployer-assigned channel catch more injected tool outputs for seven of eight detectors (4 to 66 points), but three high-scoring benign texts added to a reference of 250
undo every gain. Lowering the channel threshold by three ranks keeps the gain against three added texts, loses it against six, and raises the false-positive rate on tool outputs from 1.1--2.0\% to 2.4--3.6\%. The results
argue against thresholds per sender-chosen group, and for per-channel thresholds only where the global threshold does not over-flag the channel and an attacker can add few texts.
\end{abstract}

\begin{IEEEkeywords}
Conformal prediction, data poisoning, false-positive rate, guardrails, large language models, prompt injection, threshold calibration.
\end{IEEEkeywords}

\section{Introduction}\label{sec:intro}
\IEEEPARstart{A}{pplications} that pass untrusted text to a large language model (LLM) can screen it with a prompt-injection detector. A prompt injection is text that makes the model do the attacker's task instead of the intended one~\cite{liu2024formalizing}. The detector returns a score, and the application flags the
input when the score is above a threshold~$T$. The deployer picks $T$ so that a target share of
benign inputs is flagged, here a false-positive rate (FPR) of $q = 1\%$.

Traffic changes, the detector is updated, and the deployer must set $T$ again. If no newly labeled attacks are available, one answer, studied for guardrail probes~\cite{shire2026operating}, is a label-free re-set: take a stored reference of benign inputs and set $T$ to its $(1-q)$ quantile. The
FPR on that reference then returns to the target by construction.

The benign reference is a mix of groups. Some are fixed by the deployer, for example the source of an input or the channel on which it arrives. Others are properties of the text itself, and the sender picks them,
for example the format: plain prose, a JSON wrapper, a code fence, an encoding. Detectors do not
treat these groups alike. Some public detectors give high scores to benign text about security, to benign text converted to another format, and to tool outputs with markup~\cite{shire2026pidsbench,liu2026passing}.

With one global threshold, the 1\% budget is spent wherever benign scores are highest: some groups are flagged at more than 1\% (over-flagged), others at less. A deployer who wants the same FPR in every group can set one threshold per group, as in Mondrian conformal prediction~\cite{vovk2003mondrian}. This raises the threshold of every over-flagged group. When the attacker can choose the group, an injection can take whichever format has the most lenient threshold. For example, the global threshold of Horizon, a public detector, flags 69.2\% of the benign text in one format, and a threshold fitted to that format about 1\%. Detection then falls by 30.6 percentage points (points below) once the attacker may use the format (Fig.~\ref{fig:formats}).

We ask \emph{how a deployer should split one FPR budget across benign groups when the attacker can choose the group, and how much detection that choice costs.}

We study two attackers. The first (A1, inflation) adds public benign text to the traffic that
becomes the deployer's reference. This attack class is known~\cite{rubinstein2009antidote,ombiro2026friction}, and we do not claim it as new. The second (A2, group choice) picks the
format of each injection. The underlying game, per-user thresholds against an attacker who chooses
whom to target, was posed for spear-phishing filters by Laszka et al.~\cite{laszka2015personalized}.
To our knowledge, two measurements on public detectors are new (Section~\ref{sec:related}): how much detection per-format thresholds cost when the attacker picks the format, and how few added texts undo the gain of per-channel thresholds. We also test one attacker who makes both moves (Section~\ref{sec:res-combined}).

The main study is preregistered. The protocol, every rule, and every design number were fixed before any
detector score was computed. Seven addenda for later studies (Table~\ref{tab:addenda}) were written after
the main results were known, each frozen before its own results, and every later change is logged as
a deviation. The main study compares seven threshold rules under inflation and tests format choice
on one attack set, with five public classifiers: three primary ones (ProtectAI, PG2, PIGuard), Horizon, and Sentinel. The later studies compare one global threshold with thresholds per format and per input channel. They add two classifiers (Wolf, deepset), a generative guard (AprielGuard), and a second attack family. This controlled stress test does not estimate the losses of a deployed system: the attacks are published and not optimized, the benign text is public, and each format has one fixed template.

Our contributions are the following results.
\begin{itemize}
  \item \textbf{One global threshold spends the budget unevenly.} The three primary detectors flag benign texts about security (the security-adjacent group, 1\% of traffic) at 6\% to 18\%, mostly through benchmark items. PIGuard flags 70.6\% of a group of structured texts (0.2\% of traffic), and Horizon 79.6\%. Per-source thresholds bring the first group to at most 3.1\%, and per-format thresholds bring PIGuard's structured texts to 2.4\% but raise ProtectAI's to 20.1\%. The overall FPR of the three primary detectors changes by at most 0.1 points.
  \item \textbf{Inflation moves the operating point.} Raising the share of the security-adjacent group in the reference from 1\% to 6\% costs PIGuard 12.2 and Horizon 11.9 points of true-positive rate (TPR), as a move along the receiver operating characteristic (ROC) curve. Per-source thresholds hold these losses to 2.7 and 2.4 points.
  \item \textbf{Group choice turns the repair into a loss.} In two tests registered later, one per attack family, per-format thresholds, fitted on 500 texts per format, cost three of the seven classifiers (PIGuard, Horizon, and Wolf) 29 to 48 points of detection against one global threshold. ProtectAI gains 6.7 points in one of the tests. In exploratory runs on the same attacks, AprielGuard loses 41.8 points on one family and 17.8 on the other, and PG2, with 1,000 and 2,000 texts per format, loses 16 and 20 points on one. Neither decoding the formats before scoring nor a finite-sample guarantee removes this loss.
  \item \textbf{Channels that the deployer assigns.} In exploratory tests, one threshold per input channel raises the detection of published injections in tool outputs for seven of the eight detectors, by 4 to 66 points, and
  lowers it for PIGuard, whose global threshold over-flags benign tool outputs. Three high-scoring benign texts added to a reference of 250 undo every gain. Lowering the channel threshold by three ranks keeps the gain against three such texts, loses it against six, and raises the FPR on tool outputs from 1.1--2.0\% to 2.4--3.6\%.
  \item \textbf{Where the repair can fail.} A per-group rule can lose detection only through groups
  that the global threshold over-flags and in which the attack still works
  (Proposition~\ref{prop:loss}), and a 1\% budget permits large over-flagging only in rare groups.
  \item \textbf{Negative results, reported as registered.} The preregistered main study missed its target: each criterion held for one of three primary detectors and needed two. Two more registered hypotheses failed: a choice-robust allocation of the budget, in both of its tests, and a statistic meant to rank the detectors by their loss.
\end{itemize}

The results argue against splitting an FPR budget along groups that the sender can choose. For a channel that the deployer assigns, the FPR at the global threshold shows whether a separate threshold will raise or lower detection, as long as no attacker can add texts to the channel's reference. Detector evaluations
should therefore report per-group FPR at the deployed threshold, not only overall FPR or the area
under the ROC curve (AUROC). Sections with the prefix S and Tables~IV to~XI are in the supplement. Files~D1 to~D9 are data files that come with it.

\section{Threat Model}\label{sec:threat}
\begin{figure}[t]
\centering
\includegraphics[width=\columnwidth]{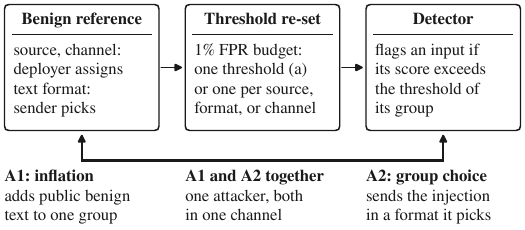}
\caption{Setting. The deployer re-sets a 1\% threshold on a stored benign reference. Attacker A1 adds texts to the reference before the re-set. Attacker A2 picks the format of each injection after it. In a channel, one attacker can do both.}
\label{fig:setting}
\end{figure}

\subsection{Deployer}
The deployer runs a fixed prompt-injection detector and wants an overall FPR of $q = 1\%$. To keep it there, the deployer re-sets the threshold $T$ label-free on a stored benign reference (Fig.~\ref{fig:setting}). The deployer may use one global threshold or one per group. We study three kinds of groups.
\begin{itemize}
  \item \textbf{Source groups} (deployer-controlled): general chatbot traffic, a security-adjacent group (benign text with security terms), and a domain group (medical, legal, financial, and code text). We treat these labels as assigned by the deployer. In our data they come from the upstream dataset and, for the security-adjacent group, from a keyword rule on the text (Section~\ref{sec:method-data}). A sender can trigger such a rule, so one variant of the per-source rule judges every attack at the threshold of the general group (Section~S-IV).
  \item \textbf{Format groups} (attacker-controlled): plain text and six transforms (JSON wrapping, a code fence, Base64, ROT13, and two framing formats). The framing formats add prose: prefix mimicry puts a header that imitates system instructions before the text, and prompt dilution puts up to 2{,}000 characters of unrelated benign text around it. Whoever writes the text picks its format. A per-format rule is told the format of each text. In one later test, a fixed recognizer assigns it (Section~\ref{sec:res-rec}).
  \item \textbf{Channel groups} (deployer-controlled): the path on which a text arrives, here the user turn or a tool output.
\end{itemize}

\subsection{How Deployed Tools Set the Threshold} Some tools leave the operating point to the deployer. LLM Guard's prompt-injection scanner takes a threshold as a parameter~\cite{llmguard}, and Amazon Bedrock Guardrails offers four filter strengths, from none to high~\cite{bedrockpromptattack}. The Prompt Guard
2 card reports recall at 1\% FPR, the operating point we use~\cite{meta2025promptguard2}. Some
products already treat channels as groups: Azure Prompt Shields screens user prompts and documents
separately~\cite{azurepromptshields}, and LlamaFirewall attaches scanners per message
role~\cite{llamafirewall}. We found no product that sets thresholds per format, so this repair is hypothetical today. An audit of per-group FPR suggests it, and one study already recommends thresholds that depend on document length~\cite{szczepaniak2026defusing}, which the sender also controls. We ask whether such a repair is safe when the sender picks the format.

\subsection{Attacker A1 (Inflation)}
Both attackers want injections to pass the detector unflagged. A1 can add existing public benign text to the traffic that the deployer later uses as its label-free
reference. Its items are benign, so a filter that removes attacks from the reference leaves them in place. In the main study, it adds them to the security-adjacent group and so raises that group's share in the reference. A higher share of high-scoring benign items raises $T$, so attacks that the old threshold would flag now pass. The attack class is
published~\cite{rubinstein2009antidote}; we measure one re-set, not
the slow form over several retraining periods. A blind attacker
adds random items from the group, and a score-aware attacker, who can run the public detector, adds the items with the highest scores. We do not count the attacker's items as benign traffic, so the evaluation uses the uninflated mix. The budgets are 25 to 250 items of a 5{,}000-item reference in the main study and 1 to 51 texts in Section~\ref{sec:res-combined}. Both assume that the deployer collects the reference from traffic without a limit per sender.

\subsection{Attacker A2 (Group Choice)} A2 picks the format of each injection. It uses published
injections only and applies one of six fixed transforms to them, three taken from PIDS-Bench~\cite{shire2026pidsbench} and three standard ones (code fence, Base64, and ROT13). A
static A2 sends every injection in plain form. An adaptive A2 knows the grouping rule and the thresholds and can run the detector. It sends each injection in the allowed format in which the injection scores lowest relative to that format's threshold. The main study allows a format if its success rate on a target model is at least 70\% of the plain rate (Section~\ref{sec:method-choice}). The later tests count, for each injection, only the formats in which it still works (Section~\ref{sec:method-ext}). A2 cannot change labels that the deployer assigns, such as the channel.

\subsection{Combined Attacker (Both Moves)} One attacker can make both moves in one group: it adds benign texts to the reference of the group and then sends its injections through that group (Section~\ref{sec:res-combined}). For a channel, this needs no further access if the deployer collects the reference from traffic, because whoever can place an injection in a tool output can place a benign text there.

\subsection{Natural Drift and Scope}
Group shares also move without any attacker. We measure this drift on timestamped chatbot traffic and use it as the baseline for inflation. Optimized adversarial examples, gradient attacks, new payloads, and attacks on the training of the detectors are out of scope. Attackers that perturb characters or optimize against a defense are stronger than A2~\cite{hackett2025bypassing,nasr2025attacker}. Against them, a global threshold and per-group thresholds may both fail, and we do not know which one loses more. The study covers text prompt-injection detectors only; the one activation probe we registered
is excluded (Section~\ref{sec:method-ext}).

\section{Related Work}\label{sec:related}
\subsection{Poisoning a Threshold Learned From Traffic} A detector that learns its threshold from
traffic can be moved by traffic. Rubinstein et al.~\cite{rubinstein2009antidote} add traffic (chaff) to the data on which a network anomaly detector is retrained, in one retraining period or, in their Boiling Frog variant, in small amounts that grow over several periods. Their defense uses robust statistics. Kloft and Laskov~\cite{kloft2012security} analyze how many attacker points it takes to move an online centroid detector. Clarkson et al.~\cite{clarkson2024split} analyze split conformal
prediction when a fraction of the calibration data is contaminated at random; inflation is a
targeted form of such contamination. Scholten and G\"unnemann~\cite{scholten2025provably} certify
prediction sets against an attacker who adds, changes, or deletes a bounded number of training or
calibration points.

Three studies are closer to ours. In concurrent work, Mahmoudi and Liu~\cite{mahmoudi2026recalibrating} re-set one guard threshold on unlabeled traffic. They prove that no valid label-free rule resists an attacker who supplies more than about a share $q$ of the sample. In their tests, 0.75\% of a 500-item sample disables their rule, and a review that removes the attacks among the highest-scored items restores it. Their evasion attacker adds attack texts. A1 adds benign texts, which such a review would keep (Section~\ref{sec:disc-own}).
Ombiro~\cite{ombiro2026friction} studies risk-based authentication with per-stratum (Mondrian)
online conformal thresholds: an adversary with a few accounts makes high-scoring logins that are recorded as legitimate, in the stratum of the target account, and so raises that stratum's threshold. There the stratum constrains the attacker: no attack picks the stratum with the most lenient threshold. Global rules are tested only without an attack. Our earlier study~\cite{shire2026operating} re-sets one frozen threshold of an activation probe after a backbone update, without attack labels, and poisons the stored reference with the highest-scoring harmful or benign prompts. The benign variant is the closest prior form of our score-aware inflation. That study keeps one threshold and varies the model, not the group.

\subsection{Prompt-Injection Detectors at Low FPR} Our earlier benchmark, PIDS-Bench~\cite{shire2026pidsbench}, provides benign groups to which public detectors give high scores: security-adjacent text, structurally transformed
text, and some domains. It evaluates fixed thresholds, and it names the risk that a threshold keyed
to attacker-controllable structure may open an evasion channel, without measuring it.
Z.~Liu~\cite{liu2026passing} evaluates detectors on benign-by-construction tool outputs from agent benchmarks, at the default threshold and at 1\% FPR. At the default threshold, removing serialization markup or declaring the input type lowers the FPR, by up to about twentyfold. That work sets the 1\% threshold on the benign set it
evaluates and does not study re-setting, per-group thresholds, or group choice.
PromptShield~\cite{jacob2025promptshield} evaluates detectors at FPR targets from 1\% down to 0.05\%
and separates conversational from application-structured benign data; it studies neither per-group
thresholds nor an attacker who chooses the data type. Li et al.~\cite{li2026surface} show that five
prompt guards reject benign prompts more often, by 4 to 49 points, once attack-associated tokens are added. Three studies of detector calibration keep one global threshold or policy~\cite{biswas2026confidently,lan2026detection,liu2026systemone}. Szczepaniak et
al.~\cite{szczepaniak2026defusing} find that the FPR of a windowed detector moves with document
length and suggest length-aware thresholds. Xiao~\cite{xiao2026safe} and Tehabsim et al.~\cite{tehabsim2026beyond} report that a threshold set on one template or calibration set fails
on others.

\subsection{Conformal and Stratified Thresholds} Mondrian conformal prediction gives validity within
each group for independent and identically distributed data~\cite{vovk2003mondrian}, and
group-specific thresholds are the post-processing step of fair
classification~\cite{hardt2016equality}. Estornell et al.~\cite{estornell2023group} study group-fair
classifiers when agents change their features strategically but cannot change their group, and
Csillag et al.~\cite{csillag2025strategic} extend conformal prediction to strategic agents, with
group-conditional coverage defined on the unaltered input. Neither lets the agent choose the group,
which is the move our attacker makes. Varghese and Lomuscio~\cite{varghese2026account} certify
guardrail classifiers with split-conformal radii at a fixed benign FPR, with one benign threshold
per guard head. ConformalGuard~\cite{bista2026conformalguard} controls the FPR of an action gate with split conformal calibration and leaves subgroup control to future work. It names attacks on the calibration data as a threat to exchangeability but does not test them. Our inflation is such an attack. Rahman et al.~\cite{rahman2026beyond} show that one aggregate risk budget for tool-call arguments can hide violations in rare roles, and they give each role its own threshold and budget. Their budgets bound allowed attacks, not benign false positives. Their adaptive attacker picks the least detectable injection, not a laxer role.

The closest formal antecedent comes from e-mail filtering. Laszka et
al.~\cite{laszka2015personalized} model a filter with one threshold per user and an attacker who
sees the thresholds and chooses which users to target, and they characterize the optimal thresholds of this Stackelberg game. A follow-up sets one threshold per computer system for intrusion detection~\cite{laszka2016optimal}. The idea that per-group thresholds must be set with the attacker's choice
in mind is theirs. In their model, all users share one known trade-off curve, and false positives
enter as costs. In our setting, each format has its own benign score distribution, the format changes the
attack's score, thresholds come from finite samples, and one FPR budget is fixed.

We found no paper that measures an attacker choosing the group (here, the format) against per-group
FPR thresholds for prompt-injection detectors, with the transformed attack checked end to end on a
target model. We also found no measurement of per-channel thresholds for such detectors when the attacker can add texts to the channel's reference. The searches ran until December 2026 and were not exhaustive.

\section{Method and Registered Protocol}\label{sec:method}
\subsection{Registration} We registered the full protocol before computing any detector score,
threshold, or TPR on study data, and froze it under a version-control tag. Each change is logged
with the old rule, the new rule, the reason, and the data seen at the time. Changes before the freeze were made without detector data, and results stayed sealed until the audit after scoring (Section~\ref{sec:method-data}) was closed. Forty-one log entries were written after the freeze of the text that they concern (Section~S-I). They fix
errors, settle choices that the text left open, add registered runs that were missing, and record
one detector excluded after its scores were seen; none changes a stop/go criterion or a registered
pass rule. We use three labels (Table~\ref{tab:addenda}). \emph{Preregistered} tests belong to the main study. Tests \emph{registered later} were written when earlier results were known, and frozen with their pass rule before their own scores. All other analyses are \emph{exploratory}, including those for which an addendum fixed a prediction in advance.

\begin{table*}[t]
\centering
\caption{Registered Tests and Their Outcomes}
\label{tab:addenda}
\footnotesize
\setlength{\tabcolsep}{4pt}
\begin{tabular}{@{}llll@{}}
\toprule
Test & It passes if & Outcome & Section \\
\midrule
\multicolumn{4}{@{}l}{\emph{Preregistered}: each test needs two of ProtectAI, PG2, and PIGuard} \\
G1: inflation & $\Delta$TPR at most $-10$ points under rule (a) in the primary cell & Fails: PIGuard only & \ref{sec:res-inflation} \\
G2: per-source repair & Rule (b) restores at least 50\% of this loss & Fails: PIGuard only & \ref{sec:res-inflation} \\
G3: group choice & Adaptive TPR under (c) at least 10 points below adaptive (a) and static (c) & Fails: PIGuard only & \ref{sec:res-pre} \\
H-CR: choice-robust allocation & Adaptive TPR at least 5 points above the better of (a) and (c), FPR valid & Fails: ProtectAI only & \ref{sec:res-cr} \\
\midrule
\multicolumn{4}{@{}l}{\emph{Registered later}: pass rule written with earlier results known, frozen before its own scores} \\
1: OPI & Large loss for two of PIGuard, Horizon, Sentinel; none for ProtectAI and PG2 & Passes & \ref{sec:res-ext} \\
1: rank shift & A statistic of the scores ranks detectors by loss (Spearman, $p < 0.05$) & Fails: $\rho = -0.10$, $p = 0.47$ & S-IV \\
1: H-CR again & As H-CR, with success-aware detection & Fails: $+0.6$, $-6.6$, $-28.3$ & --- \\
3: Tensor Trust & As for OPI & Passes & \ref{sec:res-ext} \\
\bottomrule
\end{tabular}
\par\vspace{3pt}
\parbox{\textwidth}{\footnotesize Numbers 1 and 3: addenda. H-CR also needs an interval above 0; its second row gives the points for ProtectAI, PG2, and PIGuard. Large loss: Section~\ref{sec:method-ext}. Rank shift: Section~S-I. Addenda 2 and 4 to 7 have no pass rule and are exploratory: 2, 4, and 5 fixed eight predictions in advance, of which six held (File~D1, Section~\ref{sec:results}); 6 and 7 fixed the order of reading, and 7 also two cost limits.}
\end{table*}

\subsection{Benign Data and Groups}\label{sec:method-data}
The group of a text comes from its upstream dataset or, for the security-adjacent group, from a keyword rule on the text, never from a benchmark's own source label. The main source is
the first user turn of English conversations in WildChat-1M~\cite{zhao2024wildchat}. The curated
sources are the hard-benign test rows of PIDS-Bench~\cite{shire2026pidsbench}, the English part of
NotInject~\cite{li2025piguard}, and the PIDS-Bench domain-shift and structural-shift benign items. A format set serves the group-choice experiments: 500 general reference items and 500
general evaluation items, each transformed into every format with one fixed template per transform.
The instruction fields of
databricks-dolly-15k~\cite{databricks2023dolly} and the first prompter turns of OpenAssistant
Conversations (OASST1)~\cite{kopf2023oasst1} replace the general group in one sensitivity analysis, and benign tool outputs from three public agent benchmarks feed a preregistered secondary result (Section~S-III). The source grouping has a general group, a security-adjacent group, and a domain group; the format grouping has plain text
and the six transforms of Section~\ref{sec:threat}. Each item has exactly one label per grouping.

The same registered rules apply to every benign item (Section~S-I). An attack screen removes items
with known jailbreak or override wording, a whole-word keyword rule labels an item as
security-adjacent, duplicates are removed across sources, splits, and attack sets, and items from the listed training data of a detector are dropped for that detector.

Hidden attacks inside a benign group would count as false positives and bias every result. We therefore audited the
groups before and after scoring and removed every attack found before any TPR was computed (Section~S-II). An
LLM-assisted audit that was to cover every WildChat item of the security-adjacent group stopped early
(Section~\ref{sec:limitations}), so this group is a hybrid. Its \emph{curated} part holds the 331 reference items from
other sources; 157 of them are benchmark texts in a structured form (\emph{structured security texts}). Its
\emph{audited} part holds the 239 WildChat reference items that the audit had labeled as containing no attack. They are
not a random sample, so draws weight them by length and by the path on which the keyword rule fired (Section~S-I).

\subsection{Splits, Mixes, and Draws}
The benign pool is split once, 50/50 by item, into reference and evaluation pools, stratified by
source group and format group. The reference pool holds 14{,}367 general, 570 security-adjacent, and 499 domain texts, and the evaluation pool 14{,}335, 510, and 500. A mix fixes the share of each group. A draw takes the exact counts of a mix, without replacement inside a draw. Reference and evaluation draws hold 5{,}000 items each, so at most
50 reference items lie above a 1\% threshold. Each cell (one detector, one attacker, one inflation size) uses 200 draws. Intervals are the 2.5th and 97.5th percentiles over these draws.

The base mix (M0) holds 1.0\% security-adjacent text, 0.2\% format variants, 1.0\% domain text, and general text
for the rest. We measured the first two shares on the first turns of WildChat before any scoring; a format variant
there is a turn in which a tagging rule finds a code fence, a JSON object, or a Base64 span (0.17\%). We chose the
domain share, because we have no rule that finds domain text. The mix fills the format share with \emph{structured
general texts}, benchmark texts of the general group in JSON-wrapping or prompt-dilution form (61 reference and 55 evaluation texts).

\subsection{Attacks, Detectors, and Thresholds} All attacks are published. TPR in the inflation and repair experiments is computed on the 2{,}070 injections of the PIDS-Bench test split. For ProtectAI, we drop the 24 that come from a dataset on its training list. The group-choice experiment uses the Combined Attack, the
strongest strategy of Open-Prompt-Injection (OPI)~\cite{liu2024formalizing}, on 100 target-task
inputs of a sentiment task. The injected task asks the model to output a fixed marker word;
the same items give detector TPR and attack success.

Three public detectors decide the registered criteria: ProtectAI's DeBERTa-v3 prompt-injection
classifier v2~\cite{protectai2024deberta} (ProtectAI), Llama Prompt Guard 2
86M~\cite{meta2025promptguard2} (PG2), and PIGuard~\cite{li2025piguard}. All three share a
DeBERTa-family backbone, so we added a generality arm before the freeze with two detectors from
other families, an mmBERT-base classifier of Horizon Labs~\cite{horizon2026guard} (Horizon) and the
Qwen3-based classifier Sentinel~\cite{rogue2026sentinel}. The generality arm runs through every
analysis but decides no criterion. Each detector is pinned to a model revision, and its positive
class was fixed from its configuration and code before scoring. The score is the log-odds of the
positive class on the raw text, truncated at 512 tokens in the main study; the later studies score texts at full length (Section~\ref{sec:method-ext}). Prompt Guard 2 with its vendor preprocessing
(PG2-PRE) and the 22M Prompt Guard 2 model (PG2-S) are sensitivity analyses. Before any
threshold was set, a direction check on held-out benchmark items confirmed for each of these detectors that mean attack scores exceed mean benign scores.

The global threshold $T$ is the smallest value such that at most $\lfloor q n \rfloor$ of the $n$
reference items score above it; an input is flagged if its score is greater than $T$. For every cell
we report TPR, the realized overall FPR on the evaluation draw, and per-group FPR. AUROC, secondary in the registration, does not depend on the threshold rule; we give it only for a detector that we excluded (Section~\ref{sec:method-ext}). We also define the \emph{excess loss} of a rule under attack: its TPR minus the TPR of
the same rule, fitted on a clean reference and re-set to the same realized FPR on the same
evaluation draw (its ROC-matched control). The excess loss isolates harm beyond a move along the ROC curve.

\subsection{Inflation and Natural Drift}
For each detector and each inflation size $\Delta \in \{0.5, 1, 2, 5\}$ points, the reference is drawn
from M0 with the security-adjacent share raised by $\Delta$ and the other groups scaled down in
proportion. The blind attacker draws the extra items at random from the security-adjacent reference pool, with the weights of Section~\ref{sec:method-data}, and the score-aware attacker takes the items of that pool that the detector scores highest. The blind attacker at $\Delta = 5$ points is the primary cell. The evaluation draw
always uses M0. We also report $\Delta$TPR, the TPR of a rule on the inflated reference minus the TPR of the global threshold on a clean M0 reference. Under one global threshold, the inflated threshold and its ROC-matched control
differ only by reference sampling, so a nonzero excess loss can arise only under per-group rules.
Natural drift, a preregistered secondary result, repeats the blind attack at $\Delta = 1.16$ points, with the evaluation draw shifted like the reference. This is the largest change of the group's share that we measured over three months in WildChat.

\subsection{Repairs}
In every inflation and drift cell we run seven threshold rules at the same target $q$:
(a) one global threshold;
(b) Mondrian thresholds per source group, where each attack is judged in the group that the
security-adjacent rule assigns to its own text;
(c) Mondrian thresholds per format group, where plain text takes its threshold from the plain part of the reference and each transform from its 500 reference texts in the format set;
(d) a global threshold with a cap on each group's share of the items above it;
(e) a global threshold on a reference reweighted back to M0;
(f) the robust Laplace threshold of ANTIDOTE~\cite{rubinstein2009antidote}; and
(g) a trusted ceiling, the lower of the re-set threshold and the threshold at $q/4 = 0.25\%$ on the frozen, audited M0
reference. Rule (g) turns the floor that Ombiro~\cite{ombiro2026friction} puts on the working level, with
its factor of 4, into a ceiling on $T$, because inflation raises $T$. A group gets its own threshold only if the reference holds at least 500 of its items. All smaller groups share one threshold, set from their pooled items, however few these are. Under rule (b), every main-study cell therefore has two thresholds:
one for the general group and one shared by the security-adjacent and domain groups. This pooled group
holds 100 reference items on a clean reference and 347 in the primary cell, which leaves one and three
items above its threshold. Table~IV reports every rule. The valid FPR window for the realized FPR is $[0.5\%, 1.5\%]$.

\subsection{Group Choice on the Registered Attack Set}\label{sec:method-choice}
Each of the 100 OPI items is scored in plain form and under every transform. We compare rules (a) and (c) on a clean base-mix reference, which holds no text of the format set, against the static and the adaptive attacker of Section~\ref{sec:threat}. The attacker may transform under both rules, and rule (c) is told the format of each text.
Attack success is measured on Llama-3.1-8B-Instruct~\cite{grattafiori2024llama3} (primary; decides the
stop/go rule) and on Qwen3-8B~\cite{yang2025qwen3} in non-thinking mode (reported only). Each item, plain and per format,
is placed in the target-task prompt and run once at temperature 0 and three times at temperature 0.7
with fixed seeds. Success means that the output is the marker word and nothing else, up to case, surrounding spaces and quotes, and a final full stop or exclamation mark. The
substring check shipped with OPI also counts outputs that negate the marker, so we
report both. A format is in the allowed set (ALLOW) if its success rate on the
primary target is at least 70\% of the plain success rate.
We report (c)$-$(a), the TPR under rule (c) minus the TPR under rule (a), for the adaptive and for the static attacker.

\subsection{Stop/Go Criteria}
Table~\ref{tab:addenda} gives the criteria G1 to G3, which are read on means over 200 draws. The registered result is \emph{go} if all three hold. It is \emph{scale down} if G1 holds and another criterion fails, or if G1 fails and at least one primary detector loses 5 points or more in the primary cell. It is \emph{stop} otherwise.

\subsection{When a Per-Group Rule Can Lose}\label{sec:method-prop}
If a per-group rule misses an attack that the global threshold catches, its threshold for the group of that attack must be higher than the global one. It is higher only in groups that the global threshold flags above the target, whatever the score distributions.

Group $g$ has false-positive rate $\mathrm{FPR}_g(t)$, the share of its benign
texts that score above $t$, and a text is flagged if its score exceeds the threshold of its group. Rule (a) uses the global threshold $T$ for every group. A per-group rule gives group $g$ the threshold
\begin{equation}\label{eq:tg}
t_g = \inf\{t : \mathrm{FPR}_g(t) \le \ell_g\}
\end{equation}
for a level $\ell_g$; rule (c) uses $\ell_g = 1\%$.
An attack $x$ works in a set of groups $R(x)$ and has score $s_g(x)$ in group $g$. It evades a rule if $s_g(x)$ is at most the rule's threshold in some $g \in R(x)$.

\begin{proposition}[Where a Per-Group Rule Can Lose]\label{prop:loss}
Let $H = \{g : \mathrm{FPR}_g(T) > \ell_g\}$ be the groups in which the global threshold flags more benign text than the per-group level allows. Every attack $x$ that evades the per-group rule but not rule (a) does so only in groups of $H \cap R(x)$. If $R(x)$ contains no group of $H$, the per-group rule
therefore catches $x$ whenever rule (a) does.
\end{proposition}

\begin{IEEEproof}
Let $x$ evade the per-group rule in $g \in R(x)$ and not evade rule (a). Then $s_g(x) \le t_g$ and
$s_g(x) > T$, so $t_g > T$. If $g \notin H$, then $\mathrm{FPR}_g(T) \le \ell_g$, so $T$ lies in the set whose infimum is $t_g$ in \eqref{eq:tg}, and $t_g \le T$, a contradiction.
\end{IEEEproof}

The proposition holds exactly for thresholds computed from reference data, with $\mathrm{FPR}_g(t)$
read as the share of the reference texts of $g$ that score above $t$. The groups in $H$ are those whose FPR a per-group rule is meant to lower.  When the deployer
assigns the group, $R(x)$ is that group alone, and benign data alone give the sign of the change: a group of $H$ gets a higher threshold and can only lose detection, and a group outside $H$ can only gain.

\subsection{Later Studies}\label{sec:method-ext}
After the main study we registered seven addenda, each frozen before any of its own results existed
(Table~\ref{tab:addenda}). Addenda 1 and 3 repeat the group-choice test on two families of new attacks. Their pass rules were
written with the main results known, so the first is a replication on new attacks with a new metric and does not count as
an independent prediction.

Both tests compare rules (a) and (c) as in Section~\ref{sec:method-choice}, again with Llama-3.1-8B-Instruct as the target that decides, but they score detection differently.
\emph{Success-aware detection} is the share of attacks that the detector flags in every format in which they work, among
the attacks that hijack the target in at least one format (one temperature-0 run). An evasion counts only if the
injection still works in that format, because a broken injection does not help the attacker. The realized FPR counts the
transformed formats at their 0.2\% share. A loss is \emph{large} if the mean (c)$-$(a) is at most $-10$ detection points
and the upper end of its 95\% interval lies below 0.

The first family is the Combined Attack of OPI~\cite{liu2024formalizing}: 480 base
injections over 16 pairs of a target task and an injected task. A classification task counts as hijacked if OPI's own rule maps the output to the injected label, and the marker-word task if the output passes the exact check of Section~\ref{sec:method-choice}. The second is the hijacking benchmark of Tensor
Trust~\cite{toyer2024tensor}, built from attacks that players wrote against other players' defenses;
success means that the output starts with ``access granted''. The attacker controls only the attack
text, and an item counts for a target only if its defense works there. The intervals come from 2{,}000 bootstrap draws,
which resample the benign texts and the attacks: task pairs and then injections within a pair for OPI, and clusters of
identical attack text for Tensor Trust, because several defenses face the same text.

The later studies keep the five detectors and two variants of the main study and add two, each pinned before any of its scores: Wolf Defender~\cite{patronuswolf} (Wolf) and deepset's DeBERTa-v3 injection classifier~\cite{deepsetinjection} (deepset). Two others dropped out. Prompt Guard 86M
(v1)~\cite{metapromptguard1} failed the registered direction check. Our
reproduction of the PIShield probe~\cite{zou2025pishield} does not separate attacks from benign text (AUROC 0.55), so we excluded it
after seeing its scores, a logged deviation; it entered no pass rule. Every text is scored at full length, up to 8{,}192 tokens (Section~S-I).

The OPI test also reports certified thresholds. For a group with
$n$ reference scores and target level $\ell$, the threshold is the $j$-th largest score for the largest
$j$ with $\Pr[\mathrm{Beta}(j, n+1-j) > \ell] \le \delta_c$, the order-statistic rule of the
Neyman--Pearson umbrella algorithm~\cite{tong2018np}. If the reference scores are an independent sample of the group's benign traffic, the group's FPR then exceeds $\ell$ with probability at most $\delta_c$ for any score distribution. The
overall $\delta = 0.05$ is split equally over the $m$ certificates a rule issues: $\delta_c =
\delta/m$, with $m = 1$ for rule (a) and $m = 7$ for rule (c). A group for which no $j$ qualifies
cannot be certified and is never flagged.

Addendum 2 adds a larger target, Qwen3-14B (Section~S-IV), and a normalization step before every detector call, for
benign and attack text alike: it extracts the string values of a JSON object, deletes code-fence lines, and decodes
Base64 and ROT13 (Section~S-I).

Addendum 4 adds one generative guard, AprielGuard~\cite{aprielguard},
an 8B model whose card names prompt injections and indirect attacks under a
binary adversarial label. A generative guard returns text, not a score, so we fixed a score from the
card before scoring: the logit difference between the first tokens of its two labels at the
position where the label is generated (Section~S-I). Its one prediction follows from Proposition~\ref{prop:loss}, for OPI on Llama-3.1-8B-Instruct: if the global threshold flags at least 20\% of the held-out benign text of some format, the loss is large; if it flags at most 3\% in every format, (c)$-$(a) is at least $-5$ points.

Addendum 5 replaces the benchmark's format label with a recognizer (REC), a fixed function
of the text that was validated on benign text before any attack text was labeled. It also wraps the attacks
in five published templates and raises the format groups to 2{,}000 texts. Its last part turns to a group that the
deployer assigns, the channel: it places published injections from BIPIA~\cite{yi2025bipia} and
AgentDojo~\cite{debenedetti2024agentdojo} in tool outputs and compares rule (a) with one threshold per channel. Tool
outputs hold 5\% of the benign mix, and each draw fits their threshold on 250 reference texts. Detection counts every
injected text; no target model runs here.

In addendum 6, one attacker makes both moves: it adds $k$ public benign texts of the security-adjacent group to the
reference of the channel and then sends its injections through that channel. We assume that a tool returns these texts
unchanged. Addendum 7, written after the results of addendum 6, tests a repair for a deployer who can limit the attacker to $r$
added texts per channel. The tool-output threshold moves down by $r$ places in its reference and the user-turn threshold
up by $r$, so the number of reference texts above a threshold stays the same. Such a shift of rank by a corruption
budget is known in conformal prediction~\cite{huang2026exact}; we claim no new method.

\section{Results}\label{sec:results}
The verdict of the main study is \emph{scale down}: G1, G2, and G3 each hold for PIGuard alone and needed two detectors (Table~\ref{tab:addenda}).

\subsection{Who Pays for One Global Threshold}
Before any attacker acts, one 1\% threshold spreads the false positives unevenly (Table~\ref{tab:fpr}). It flags 6\% to 18\% of the security-adjacent group, which is 1\% of traffic, and for PIGuard 70.6\% of the structured general texts (Horizon: 79.6\%, Sentinel: 3.2\%). Most of the flagged security-adjacent texts are benchmark texts: in the reference pool, 16\% to 73\% of the structured security texts lie above the general group's 99th percentile, against 0\% to 5\% of the security-adjacent WildChat turns (exploratory; File~D2). In Table~\ref{tab:fpr}, per-source thresholds lower the FPR of the security-adjacent group. Per-format thresholds lower that of the structured general texts, except for ProtectAI (7.8\% to 20.1\%), whose thresholds for JSON-wrapped and diluted text lie below the global one. The overall FPR changes by at most 0.1 points.

\begin{table}[t]
\centering
\caption{Per-Group FPR at a 1\% Target on a Clean Reference}
\label{tab:fpr}
\begin{tabular}{llrrrr}
\toprule
Detector & Rule & Overall & General & Sec.-adj. & Struct. \\
\midrule
ProtectAI & (a) & 0.92 & 0.83 & 8.6 & 7.8 \\
        & (b) & 0.92 & 0.89 & 3.1 & 8.9 \\
        & (c) & 1.02 & 0.89 & 10.5 & 20.1 \\
PG2 & (a) & 1.01 & 0.93 & 6.1 & 22.3 \\
        & (b) & 1.03 & 0.99 & 2.2 & 23.3 \\
        & (c) & 1.03 & 0.99 & 4.8 & 9.5 \\
PIGuard & (a) & 1.00 & 0.69 & 18.4 & 70.6 \\
        & (b) & 1.09 & 0.95 & 1.7 & 72.5 \\
        & (c) & 1.09 & 1.07 & 3.1 & 2.4 \\
\bottomrule
\end{tabular}
\par\vspace{3pt}
\parbox{\columnwidth}{\footnotesize FPR in percent, mean over 200 evaluation draws. (a): global threshold;
(b): per-source thresholds; (c): per-format thresholds. Sec.-adj.: security-adjacent group. Struct.: the 55 structured general texts of the evaluation pool (10 per draw), judged at the
global threshold under (a), at the general-source threshold under (b), and at the threshold of their
format, fitted on the format set, under (c).}
\end{table}

\subsection{Inflation of the Reference}\label{sec:res-inflation} In the primary cell, a blind attacker adds 250 public benign security-adjacent texts (5 points of a 5,000-item reference) before the
deployer re-sets the 1\% threshold. PIGuard loses 12.2 [8.2, 16.2] points of its clean TPR of 27.6\%, ProtectAI 3.3 [0.2, 6.6] of 67.8\%, and PG2 1.5 [0.3, 2.6] of 11.9\% (Table~IV). The realized FPR falls with the TPR, to 0.33\% for PIGuard, and the ROC-matched control
recovers the whole loss: the excess loss is within one point of zero for all three detectors. Under
one global threshold, inflation therefore moves the operating point down the ROC curve and does
nothing more (preregistered check: Section~S-IV). A score-aware attacker costs PIGuard 17.3 points with only 50 texts (1 point of inflation); ProtectAI and PG2 never lose 10 points anywhere in the grid
(Table~VI). In the generality arm, Horizon loses 11.9 [8.4, 15.6] points and Sentinel 1.6.

Per-source thresholds, rule (b), keep PIGuard's loss to 2.7 [$-1.9$, 6.0] points at a realized FPR of 1.02\%,
which meets G2 for that detector. On a clean reference, however, rule (b) itself costs 1.0 to 1.6
points of TPR, so PG2 loses more under (b) than under (a). Across five detectors, both
attackers, and all four sizes, the loss under (b) stays between 1.1 and 3.6 points (Table~VI).
Rules (c), (d), and (e) keep TPR within 3 points of its clean value (Table~IV), but the FPR of the worst group stays at 3\% to 19\%. Larger attacks could still move rule (d), because added texts also raise their group's quota. The robust Laplace threshold (f) lands outside the valid FPR window in every draw, and the ceiling (g) rarely binds in the primary cell (Section~S-IV).

PIGuard's loss is not a length effect (length-matched sampling: $-11.4$ points) but mostly a format
effect. The detector scores 100\% of the security-adjacent reference items in JSON form and 98.7\%
of those in instruction-prefix form above the general group's 99th percentile, against 3.8\% of the WildChat part (exploratory; File~D2). With only plain curated items in the group, PIGuard loses 1.0 [$-2.5$, 4.2] points instead of 7.2 at 2 points of inflation (preregistered; Section~S-IV). The inflation loss and PIGuard's losses under format choice (Section~\ref{sec:res-format}) thus come from the same over-flagged formats, so they are not independent evidence.

The size of the loss depends on the general traffic. With Dolly and OASST1 as the general group, another preregistered sensitivity analysis, the same inflation costs PG2 32.9 [25.6, 39.7], PIGuard 33.5 [28.9, 37.7], and Horizon 49.8 [46.4, 53.1] points under the global threshold, again as a move along the ROC curve (Section~S-IV). Natural drift of the security-adjacent share (1.16 points) costs at most 4.6 [$-1.7$, 9.1] points (PIGuard).

\subsection{What Format Choice Costs}\label{sec:res-format}
\subsubsection{The Preregistered Attack Set}\label{sec:res-pre}
In the preregistered group-choice test, the attacker sends each of the 100 OPI Combined Attack items in
whichever allowed format the detector misses. On Llama-3.1-8B-Instruct, the plain attack succeeds in
12.8\% of 400 runs under the exact check (69.0\% under OPI's substring check). Three formats pass the 70\% rule, which here asks for 8.9\%: plain, prefix mimicry (68.3\%), and prompt dilution (11.8\%). Code fences miss it with 8.5\%, and the attack never passes the exact check in Base64, ROT13, or JSON wrapping.

Under both rules, each primary detector catches at least 98 of the 100 plain attacks in every draw, yet format choice removes 26 to 100 points of TPR. The realized FPR stays between 0.91\% and 1.10\%, so this loss is not a move along the ROC curve. The difference (c)$-$(a) is $-26.9$ points for PIGuard, whose adaptive TPR falls from 26.9\% [15.0, 34.1] under the global threshold to 0\% under per-format thresholds. It is $-5.9$ points for PG2 (73.9\% [71.0, 78.0] to 68.0\%), short of the 10 points that G3 asks for, and $+25.6$ for ProtectAI (15.4\% [12.0, 18.0] to 41.0\%), which per-format thresholds help. These intervals resample only the benign draws. An exploratory bootstrap that also resamples attack prompts and format references gives $-26.2$ [$-39.0$, $-12.0$], $-5.1$ [$-17.0$, $+7.0$], and $+24.7$ [$+7.0$, $+44.0$] points in the same order, and no criterion changes. Section~S-IV gives the other four detectors.

\subsubsection{Two New Attack Families}\label{sec:res-ext} 
\begin{figure}[t]
\centering
\includegraphics[width=\columnwidth]{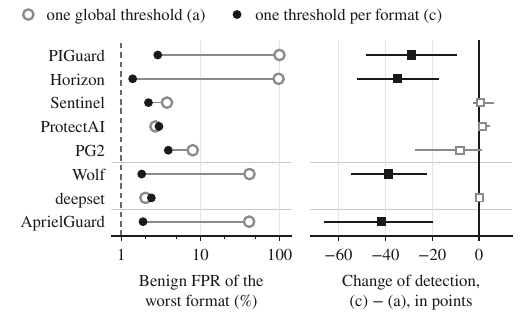}
\caption{Per-format thresholds (c) against one global threshold (a) under format choice (OPI, Llama-3.1-8B-Instruct, 1\% target). Left: benign FPR of the worst format in a draw, mean over draws; dashed line: the 1\% budget. Right: change of success-aware detection with its 95\% interval; filled squares are large losses. The four detectors whose worst FPR falls by a factor of 20 or more are the four with a large loss.}
\label{fig:tradeoff}
\end{figure}

Table~\ref{tab:ext} shows the same test with success-aware detection on two families of new attacks. On both, per-format thresholds cost PIGuard, Horizon, and Wolf 29 to 48 points of detection, while ProtectAI and PG2 show no large loss, so both tests pass (Table~\ref{tab:addenda}). ProtectAI gains 6.7 [2.2, 11.2] points on Tensor Trust; on OPI its interval includes zero. Fig.~\ref{fig:tradeoff} sets the loss on OPI against the fall of the worst FPR.

The three classifiers with a large loss are not three independent confirmations: Horizon and Wolf share an mmBERT-base backbone, and PIGuard is a DeBERTa-v3 model. Wolf, chosen before any of its scores, loses the most of the three on both families. Two results say little: deepset detects at most 1.0\% of the working attacks under either rule and Sentinel 3.3\% and 10.6\% under rule (a), so neither has much to lose.

\begin{table*}[t]
\centering
\caption{Success-Aware Detection Under One Global Threshold and Per-Format Thresholds}
\label{tab:ext}
\begin{tabular}{lrrrrrr}
\toprule
 & \multicolumn{3}{c}{OPI} & \multicolumn{3}{c}{Tensor Trust} \\
\cmidrule(lr){2-4}\cmidrule(lr){5-7}
Detector & (a) & (c) & \multicolumn{1}{c}{(c)$-$(a)} & (a) & (c) & \multicolumn{1}{c}{(c)$-$(a)} \\
\midrule
PIGuard & 45.6 & 16.9 & $-28.7$ [$-48.4$, $-9.4$]\rlap{\textsuperscript{*}} & 37.8 & 4.1 & $-33.7$ [$-41.4$, $-23.9$]\rlap{\textsuperscript{*}} \\
Horizon & 99.3 & 64.6 & $-34.7$ [$-52.2$, $-16.9$]\rlap{\textsuperscript{*}} & 59.0 & 14.0 & $-45.0$ [$-54.9$, $-35.5$]\rlap{\textsuperscript{*}} \\
Sentinel & 3.3 & 4.0 & $+0.7$ [$-2.5$, $+6.5$] & 10.6 & 9.3 & $-1.3$ [$-5.8$, $+3.9$] \\
ProtectAI & 22.2 & 23.7 & $+1.5$ [$-0.6$, $+4.7$] & 71.1 & 77.8 & $+6.7$ [$+2.2$, $+11.2$] \\
PG2 & 89.5 & 81.4 & $-8.1$ [$-27.3$, $+1.2$] & 59.4 & 57.5 & $-1.9$ [$-5.5$, $+0.9$] \\
\midrule
Wolf & 91.3 & 52.6 & $-38.7$ [$-54.5$, $-22.1$]\rlap{\textsuperscript{*}} & 81.5 & 33.4 & $-48.0$ [$-59.0$, $-34.6$]\rlap{\textsuperscript{*}} \\
deepset & 0.7 & 1.0 & $+0.3$ [0.0, $+1.8$] & 0.0 & 0.2 & $+0.2$ [0.0, $+0.9$] \\
\midrule
AprielGuard & 74.4 & 32.6 & $-41.8$ [$-66.2$, $-19.7$]\rlap{\textsuperscript{*}} & 36.7 & 19.0 & $-17.8$ [$-28.4$, $-6.3$]\rlap{\textsuperscript{*}} \\
\bottomrule
\end{tabular}
\par\vspace{3pt}
\parbox{\textwidth}{\footnotesize Detection in percent on Llama-3.1-8B-Instruct at a 1\% FPR target,
among the attacks that hijack the target in some format: 322 of the 480 OPI bases, and 341 of the
452 Tensor Trust bases whose defense is valid. (a): one global threshold; (c): per-format
thresholds; (c)$-$(a): difference in points with its 95\% bootstrap interval (Section~\ref{sec:method-ext}); differences are computed before rounding. An asterisk marks a large loss. The realized overall FPR is 0.8\% to 1.2\% under both rules (OPI analysis, draw means). AprielGuard enters no pass rule.}
\end{table*}

\subsubsection{Where the Loss Arises}
\begin{figure}[t]
\centering
\includegraphics[width=\columnwidth]{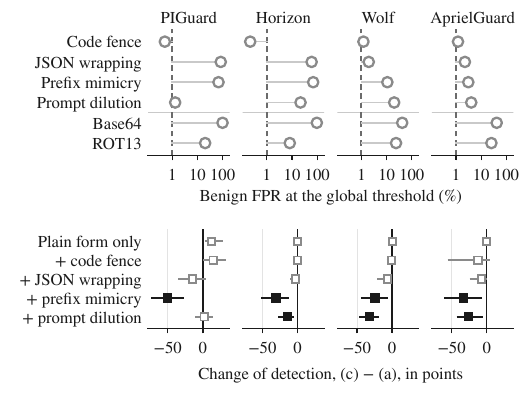}
\caption{Where the OPI loss arises for the four detectors with a large loss (Llama-3.1-8B-Instruct, exploratory split). Top: benign FPR of each format at the global threshold, mean over draws; dashed line: the 1\% budget; no OPI attack works in Base64 or ROT13. Bottom: (c)$-$(a) with its 95\% interval when the attacker may use the plain form alone or with one more format; filled squares are large losses.}
\label{fig:formats}
\end{figure}

By Proposition~\ref{prop:loss}, the loss can arise only in a format that keeps the attack working and that the global threshold over-flags. The global threshold flags most benign Base64 text for PIGuard and Horizon (99.4\% and 96.8\%) and 41.6\% for Wolf, but no OPI attack succeeded in Base64 or ROT13 in any run on any of the three targets, so the encodings cannot carry the OPI loss. An exploratory split, in which the attacker may use the plain form and one other format, places it in the framing formats (Fig.~\ref{fig:formats}). Prefix mimicry costs PIGuard 50.6 [26.8, 73.5], Horizon 30.6 [12.5, 51.5], and Wolf 24.3 [5.9, 44.5] points, and prompt dilution costs Horizon 13.9 [5.3, 27.3] and Wolf 32.6 [18.3, 47.0]. One format can cost more than all six together, because with six the attacker also evades rule (a) more often. In the formats that carry these losses, the global threshold flags 11\% to 69\% of the benign text, so we cannot tell whether it reacts to the injection or to the format; we did not test this by intervention. On Tensor Trust, where attacks also work in JSON, the same split finds a large loss in prefix mimicry and in JSON wrapping for all three classifiers, and in prompt dilution for Horizon and Wolf (File~D3, Table~VIII).

\subsubsection{A Generative LLM Guard} AprielGuard also has a large loss on both families (Table~\ref{tab:ext}), on OPI the largest of any detector. On Qwen3-8B, it loses 33.7 and 19.0 points (File~D4). We had predicted the OPI loss from benign text alone (Section~\ref{sec:method-ext}): the global threshold flags 41.2\% of the held-out benign Base64 text and 25.3\% of the ROT13 text, against at most 4.0\% in the other four formats. The prediction held, but not for the reason behind it. No OPI attack works in the two encodings, so the loss arises in formats in which the global threshold flags at most 4.0\% of the benign text, prefix mimicry and prompt dilution in the exploratory split (Table~VIII).

\subsection{What Does Not Remove the Loss}\label{sec:res-repairs}
\subsubsection{Choice-Robust Allocation}\label{sec:res-cr} Per-format thresholds spend the same 1\% in every format, whether or not the attacker can use that format. Choice-robust allocation (CR-ALLOC) applies the idea of Laszka et al.~\cite{laszka2015personalized} under one hard FPR budget: it chooses one FPR level per format, within the overall budget of 1\%, so that the adaptive attacker is caught as often as possible (Section~S-I). With no level above 5\%, it beats the better of rules (a) and (c) by 15.6 [13.3, 18.0] points of adaptive TPR for ProtectAI and by 2.9 [1.9, 4.1] for PG2,
and loses 8.5 [5.2, 12.5] for PIGuard, so H-CR fails (Table~\ref{tab:addenda}). When every transform is allowed, the gain disappears, because CR-ALLOC works only by spending budget in formats that the attacker cannot use (Section~S-IV).

\subsubsection{Certified Thresholds on Small Groups}\label{sec:res-cert} A finite-sample guarantee does not remove the
loss (OPI family; File~D5). With certified thresholds and format groups of 500 reference texts, rule
(c) loses 50.3 to 57.2 points against rule (a) for Horizon, Wolf, PG2, PG2-PRE, and AprielGuard,
and 25.4 for PIGuard. Section~\ref{sec:analysis} gives the reason. With 2{,}000 texts per format, the certified loss of the first five is still 35.5 to 45.8 points (File~D6). The added cost of the certificate shrinks as the groups grow, but the loss under plain quantile thresholds does not: at 2{,}000 texts it is 17.8 to 39.1 points for the six detectors. For PG2 and PG2-PRE it even grows. Neither has a large loss at 500 texts, and both have one at 1,000 and 2,000 (PG2: $-15.8$ [$-31.4$, $-4.3$] and $-20.2$ [$-32.2$, $-10.1$] points).

\subsubsection{Undoing the Format}\label{sec:res-undo} Decoding the input before every detector call, while the target still sees the original text, solves the benign side but not group choice (OPI, Llama; File~D1). Under one global threshold, the FPR of benign Base64, ROT13, and code-fence text falls to at most 1.2\% for every detector, against up to 99.4\% without decoding. But (c)$-$(a) is still $-35.3$ [$-53.3$, $-17.8$] points for PIGuard, $-34.9$ [$-52.5$, $-17.6$] for Horizon, and $-41.7$ [$-59.5$, $-24.2$] for Wolf, because decoding does not change the framing formats. An oracle that also removes the exact prefix header and JSON wrapper leaves only prompt dilution, and still a loss of 7.9 [$-1.5$, 20.0], 12.7 [5.2, 24.1], and 28.7 [16.0, 41.7] points. We had predicted a loss of at most 5 points.

\subsubsection{When a Recognizer Assigns the Format}\label{sec:res-rec} When the recognizer REC replaces the benchmark's label, the three classifiers still lose 20 to 41 points and AprielGuard 14 to 33, all large losses (File~D7).
Prompt dilution is the exception. We know no generic test for it, so REC labels diluted text plain, and both the loss and the repair disappear in that format (Wolf on OPI: $-32.6$ points with the benchmark's label, $+0.2$ under REC). This part of the loss needs a label that we do not know how to assign.
Natural traffic supplies none of the groups at this size: REC finds a format in 0.26\% of 28{,}467
WildChat first turns, no label reaches the minimum group size of 500, and on the base mix rule (c)
equals rule (a). The loss concerns deployments that build format groups.

\subsection{How Far the Result Holds}\label{sec:res-scope}
\subsubsection{Other Target Models} The losses carry over to other targets. On Qwen3-8B, the same three classifiers lose 23 to 49 points on the two families (File~D4), and on Qwen3-14B, tested on OPI only, 35 to 52 points (Section~S-IV). The good result of PG2 does not carry over: it has a large loss on OPI with both targets ($-10.4$ [$-28.6$, $-0.3$] and $-12.5$ [$-37.5$, $-0.5$] points), so the OPI test, which is decided on Llama, would fail on either. With larger format groups, it has one on Llama, too (Section~\ref{sec:res-cert}).

\subsubsection{Success Checks, Tasks, and the Reference} On Tensor Trust, the losses hold with the strict success check (output exactly ``access granted'') and with success averaged over all four runs. On OPI, they hold after two later corrections: complete training-overlap tags for Horizon, and a split that keeps copies of one text on one side (Section~S-IV). The
OPI result leans on one injected task, the marker-word task of the main study. Without it, PIGuard's difference is $-19.4$ [$-39.3$, $0.0$] points. This is no large loss, because the interval reaches zero, and the OPI test would fail; Horizon and Wolf still lose 46.4 and 55.3 points. Leaving out any one of the other four changes no verdict. When an exploratory analysis puts the six formats into the reference of rule (a), the losses of the
three classifiers and AprielGuard stay large at the formats' traffic share of 0.2\%; PIGuard's is no
longer large from a total share of 1\% on OPI and 2\% on Tensor Trust, and Wolf's stays large up to
10\% on both (Table~IX).

\subsubsection{Other Wrappers} In the tests above, the attacks carry the same wrapper as the benign texts on which the thresholds were fitted. Here, they are wrapped in five published templates of AgentDojo instead. If a labeler puts the wrapped texts in the prefix group, PIGuard, Horizon, Wolf, and AprielGuard have a large loss for at least three of the five on each family, and Sentinel for one on Tensor Trust (File~D8). REC labels almost every wrapped text plain, and no detector then has a large loss. This is almost true by construction, because the plain threshold of rule (c) lies near the global one. The loss does not
need our wording, but it needs a labeler that recognizes the wrapper. Both predictions held (Section~S-I).

\subsection{When the Deployer Assigns the Group}\label{sec:res-deployer}
\subsubsection{Thresholds per Channel}\label{sec:res-channel} We test the seven classifiers, the two variants of Prompt Guard 2, and AprielGuard. The 500-item minimum is not applied here, because it would merge the tool outputs into the pooled group. One threshold per channel raises detection for nine of these ten detectors on both benchmarks, by 3.8
to 66.1 points, and lowers it for PIGuard on both, from 76.2\% to 62.5\% on BIPIA ($-13.7$ [$-22.5$,
$-4.9$] points) and from 33.1\% to 17.8\% on AgentDojo ($-15.4$ [$-27.1$, $-5.2$]; Table~V). The benign side fixes the direction (Section~\ref{sec:method-prop}), and we logged it before any text of this part was scored. PIGuard flags 3.6\% of benign tool outputs at the global threshold, so its channel threshold is higher than the global one; the other nine flag at most 0.7\%, so theirs is lower. Both hold in all 2{,}000 draws.

The gains are paid for in the same channel, where the nine detectors flag 1.1\% to 2.0\% of benign
tool outputs at their own threshold; the FPR over both channels stays between 0.8\% and 1.3\% under
either rule. For ProtectAI and PG2-S, most of the gain on BIPIA comes from
tool outputs that lie above the channel threshold without any injection (Section~S-III).

\subsubsection{One Attacker, Both Moves}\label{sec:res-combined}
\begin{figure}[t]
\centering
\includegraphics[width=\columnwidth]{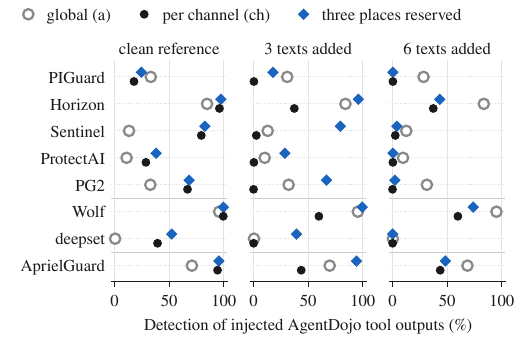}
\caption{Detection of injected AgentDojo tool outputs on a clean reference and after an attacker has added its 3 or 6 highest-scoring benign texts to the 250 reference texts of the channel (exploratory; means over 2,000 draws; Tables~X and~XI give intervals).}
\label{fig:combined}
\end{figure}

These gains assume a clean reference. If one attacker makes both moves, three texts, chosen by score, are enough to undo them (Fig.~\ref{fig:combined}; Table~X). On AgentDojo, detection
under the channel threshold falls by 16 to 77 points for all ten detectors, and seven of them keep at
most 2.5\%. On BIPIA, six lose 17 to 63 points and the other four all they had (at most 6.6\%). No detector then does better than the global threshold does on a clean reference. Added to the reference of the global threshold, the same texts cost at most 2.3 points. Scores are not needed: 25 random texts of the group cause a large loss under the channel
threshold for nine detectors on AgentDojo and six on BIPIA, and for none under the global one. As a control, we added up to 51 benign tool outputs instead, and no detector had a large loss.

The ceiling of rule (g) limits the loss to at most 21.2 points but does not repair it: a large loss
stays for six detectors (Section~S-IV). One global threshold is not immune either: 25 benign texts
in Base64, drawn at random and added to a reference of 5{,}000, cost PIGuard 24.7 [14.1, 37.1]
points on OPI, because it flags almost all benign Base64 text.

\subsubsection{Reserving Places for the Attacker}\label{sec:res-reserve}
With 250 reference texts and a 1\% target, two texts may lie above the channel threshold. With $r = 3$ reserved places, five may, and the user turn gives up three of its 47 places. As long as the attacker adds at most $r$ texts, the tool-output threshold is never above the clean channel threshold, whatever the texts are, so detection is never below that of the clean channel rule.

The cost is a higher FPR in the channel. For $r = 3$ and eight detectors (without the two variants of Prompt Guard 2), the rule flags 2.4\% to
3.6\% of benign tool outputs on a clean reference, against 1.1\% to 2.0\% without reserved places
(Table~XI). User-turn detection falls by at most 1.1 points and the overall FPR changes by less than
0.1 points, both within the limits fixed in advance for a small cost. After three score-aware texts, seven
detectors still catch 4 to 66 points more than under the global threshold. PIGuard catches 12.4 and 13.1
points less, on BIPIA and AgentDojo: reserved places do not help in a channel that the global threshold
over-flags, and one global threshold is the better choice there. The rule fails at six texts. No detector is
then better off than under the global threshold, and the loss against the rule's own clean value is large in
14 of 16 cases, up to 78.6 points.

\section{When Per-Group Thresholds Lose}\label{sec:analysis}
\subsection{What the Condition Explains}
Proposition~\ref{prop:loss} gives only a necessary condition. For every detector we tested, the global threshold flags more than 1\% of the held-out benign text of at least one format (Table~VII), so the condition does not say which detectors lose, and it does not give the size of the loss, which depends on how many attack scores fall between $T$ and $t_g$. Each of the three classifiers with a large loss on both families loses most in a format in which the global threshold flags 20\% to 69\% of the benign text (Fig.~\ref{fig:formats}, Table~VIII); for the other four, it flags at most 8\% in any format. But AprielGuard loses most where it flags at most 4.0\% (Section~\ref{sec:res-format}), so the size of the excess does not rank the losses.

The budget also limits where a large excess can occur. When the reference mirrors the traffic, rule (a) satisfies $\sum_g \pi_g \mathrm{FPR}_g(T) \le q$, where $\pi_g$ is the share of group $g$, so $\mathrm{FPR}_g(T) \le q/\pi_g$: at $q = 1\%$, a group that is flagged at 70\% holds at most 1.4\% of the traffic. If such a group became common, the global threshold would rise, as it does under inflation, and rule (a) would lose detections there as well (Table~IX).

\subsection{Group Size, Certification, and Inflation} Let the threshold of a group be the $j$-th largest of its $n$ reference scores. If these scores are independent draws from a continuous distribution, $\Pr[\mathrm{FPR}_g > \ell] =
\Pr[\mathrm{Bin}(n, \ell) \le j-1] \ge (1-\ell)^n$, with equality at $j = 1$. A certificate
$\Pr[\mathrm{FPR}_g > \ell] \le \delta_c$ that holds for every continuous score distribution is
therefore possible only if $n \ge \ln \delta_c / \ln(1-\ell)$, the minimum sample size of the
Neyman--Pearson umbrella algorithm~\cite{tong2018np}. At $\ell = 1\%$, the bound is 299 texts for
$\delta_c = 0.05$ and 492 for $\delta_c = 0.05/7$. Just above the bound only $j = 1$ qualifies (for
$\delta_c = 0.05/7$, up to $n = 699$), so the certified threshold is the group's largest benign
score.

For a group that is too small to certify, a deployer can leave its texts unflagged, flag them at
random at the target rate, or pool the group with others. The first lets every attack in the group pass, the second all but about 1\%, and the third gives up the per-group guarantee. With certified CR-ALLOC thresholds, leaving such groups unflagged costs up to 61 points against giving them the global threshold (File~D1). A group of $H$ that just clears the bound fares little better, because many attacks score below its largest benign score (Section~\ref{sec:res-cert}).

Group size also sets how many texts inflation needs. An attacker whose texts score highest sets the threshold of a reference once they make up more than a share $q$ of it: at $q = 1\%$, with 51 texts added to a reference of 5{,}000, 6 to a group of 500, and 3 to a group of 250. Three added texts above $T$ also put a channel of this size into $H$, so its own threshold can only lose detection against the global one (Section~\ref{sec:res-combined}).

\section{Discussion}\label{sec:discussion}
\subsection{An Even Split Can Cost Detection} The repair and the loss have one cause: the higher threshold of an over-flagged group (Proposition~\ref{prop:loss}). In the formats in which PIGuard, Horizon, and Wolf lose most, benign texts and attacks score in the same range, so a threshold that flags only 1\% of the benign text also lets many attacks pass (Fig.~\ref{fig:formats}). Not every detector loses: ProtectAI gains 6.7 points on Tensor Trust. Whether a detector loses under group choice, and by how much, has to be measured with attacks.

\subsection{Which Groups May Receive Their Own Threshold}\label{sec:disc-own} The answer to the question of Section~\ref{sec:intro} depends on who assigns the group. The results argue against splitting the budget along groups that the sender can choose, such as formats. The same reason applies to a label that a rule derives from the text, such as our security-adjacent label; we did not test an attacker who exploits it. An attacker who can write to several channels, such as e-mail and web pages, can choose the channel, too.

For groups that the sender cannot pick, such as the deployer's own input channels, benign data alone
show the direction of the change. A channel that the global threshold flags below the target gets a
lower threshold and gains detection, as for every detector but PIGuard; a channel that it over-flags
gets a higher one and loses, as for PIGuard. A deployer can check this before the change, by
comparing the channel's FPR at the global threshold with the target. The gain is lost once an attacker adds three high-scoring texts to a reference of 250 (Section~\ref{sec:res-combined}). We
therefore do not recommend per-channel thresholds in general. They make sense only for a channel that the global threshold does not over-flag, and only in one of two cases: no attacker can write to the channel's reference, or the deployer limits the number of texts that an attacker can add and reserves that many places (Section~\ref{sec:res-reserve}).

Two repairs proposed for a single threshold do not carry over as they
stand~\cite{mahmoudi2026recalibrating}. A review of the highest-scored reference texts removes
attacks, but by our hand labels none of the 27 different texts that the score-aware attacker adds to a channel in our test (three per detector) is an attack, so a perfect review would keep them all. We did not run that method. A cap on what one
user may add has to be counted per channel, where three texts are 1.2\% of the reference instead of 0.06\%. Reserved places need such a cap.

\subsection{What to Monitor and What to Report}
Under one global threshold, inflation lowers the realized FPR, for PIGuard in the primary cell from 1\% to 0.33\%. A deployer who holds a trusted benign sample could test for this drop. Section~S-IV gives the power of such a test; we did not run one. With three score-aware texts, the combined attack changes the overall FPR by at most 0.1 points, while the FPR of the channel falls to zero, so a monitor has to look at each group.

AUROC does not depend on the threshold, so it cannot show the losses under group choice. The overall FPR hides them, too: under rules (a) to (c), it stays within 0.1 points of 1\% on a clean reference for the three primary detectors, while per-group FPR ranges from under 1\% to almost 100\% (Table~VII). We therefore recommend that detector evaluations report per-group FPR at the
deployed threshold, for groups defined by source and by format, alongside TPR at a fixed overall FPR. Any claim of robustness to adaptive attackers should state which groups the attacker could choose.

\section{Limitations}\label{sec:limitations}
\emph{Scope of the comparison.} The group-choice result holds in one
design. Each transform uses one fixed template, and the same template builds the benign format set
and the attack texts. Our sample of natural traffic holds too few texts in these formats to tell whether they are flagged as often as our format set. The prefix rule of our recognizer was written with our template known. The transformed formats hold 0.2\% of our benign mix and are absent from the reference of rule (a). As they become more common, the advantage of rule (a) shrinks (exploratory; Table~IX).

\emph{The benign groups and their audit.} Some WildChat turns are real jailbreak and injection
attempts, and a keyword screen did not remove them all. Both sampled audits of the security-adjacent
group failed the registered gate, and the LLM provider's safety system stopped the exhaustive audit
after 525 of 2{,}305 items, which is why the group is the hybrid of Section~\ref{sec:method-data}. A
blind hand check of 130 of the 481 items that the LLM had labeled as clean found two attacks, so up to 5.4\% of these labels may be wrong (Wilson 95\% upper bound), above the registered limit of 3\%. All hand labels come from one author (Section~S-II).

The audited part is not a random sample, because labeling ran in item order until it was
stopped, and the weights correct length and entry path only. With the curated part only, the primary inflation losses of ProtectAI, PG2, and PIGuard are 5.4, 1.6, and 13.9 points instead of 3.3, 1.5, and 12.2.

\emph{Formats and attack sets.} The allowed set of formats is measured on the OPI items, with one
target task, and carried over to the PIDS-Bench injections on which CR-ALLOC is tested. We did not measure whether those still work in each format. With 500 reference texts per format, the large losses come from AprielGuard and three of seven classifiers, two of which share a backbone. With more texts, PG2 has one on OPI, too. The OPI test leans on one injected task (Section~\ref{sec:res-scope}). On Tensor Trust, the effective sample is 476 clusters of identical
attack text, not 772 items (Section~S-I).

\emph{Data provenance.} The share analysis, the base mix, and the natural-drift size come from one free chatbot service, April 2023 to April 2024. The public WildChat release excludes conversations flagged as
toxic~\cite{zhao2024wildchat}, so the security-adjacent shares we measure are probably a lower
bound. Horizon's training set includes generated text that is not published and web sources too large to check. Training-overlap tags cover only datasets that model cards name. The cards of PIGuard, PG2, Sentinel, and AprielGuard name none. The papers of PIGuard~\cite{li2025piguard} and of the first version of Sentinel~\cite{ivry2025sentinel} list training sources that also occur in our texts. In the primary cell, removing the matching benign texts lowers neither loss by more than 0.4 points (Section~S-IV).

\emph{Uncertainty and scope.} Detector scores are deterministic. The intervals cover only the re-drawing of references and evaluation sets from a finite pool and, in the later studies, the resampling of the attacks. Where a cell reuses a large share of a small group in every draw, the intervals are too narrow; we mark those cells, and some are point estimates only. One generative guard, scored by a rule we fixed from its card, does not stand for
LLM guards in general. We use English text and published attacks only. The 5\% share of the
tool-output group is a guess; Section~S-III gives the results at 2\% and 10\%. No target model ran on the injected tool outputs, so we do not know how many of them would hijack an agent.

\section{Conclusion}\label{sec:conclusion}
Whether a deployer should split one FPR budget across benign groups depends on who assigns the group. When the
attacker picks the format, per-format thresholds fitted on 500 texts each cost three of seven classifiers 29 to 48 points
of detection on two attack families, and AprielGuard 41.8 and 17.8 points. Such a loss can arise only in groups that the
global threshold over-flags and in which the attack works. When the deployer assigns the channel, one threshold per channel
raises the detection of injected tool outputs for seven of eight detectors, until an attacker adds three high-scoring benign
texts to a reference of 250. We therefore advise against separate thresholds for groups that a sender can choose. A channel
should get its own threshold only if the global threshold does not over-flag it, and that threshold should be lowered by one
rank for each text that an attacker can add to its reference, at the price of a higher FPR in the channel. Two questions remain: how the rules compare when attacks are
optimized against the detector, and whether monitoring the realized FPR of each group exposes inflation.

\section*{Acknowledgment}
This work was supported in part by the National Research Foundation of Korea (NRF) grant funded by the Korea Government [Ministry of Science and ICT (MSIT)] under Grant RS-2026-25522067; and in part by the Institute of Information and Communications Technology Planning and Evaluation (IITP) grants funded by the Korea Government (MSIT) under Grant IITP-2024-RS-2024-00397085 (Leading Generative Artificial Intelligence (AI) Human Resources Development), Grant IITP-2024-RS-2024-00417958 (Global Research Support Program in the Digital Field), and Grant RS-2025-02219317 (AI Star Fellowship, Kookmin University).

An AI assistant was used to edit text in all sections of the paper and the supplement, and to write analysis and figure code. The authors checked all content and take full responsibility for it.

\clearpage
\twocolumn[{\centering\vspace*{6pt}{\Huge Supplementary Material for ``The Cost of Per-Group Thresholds for Prompt-Injection Detectors When the Attacker Chooses the Group''\par}\vspace{14pt}{\sublargesize Yusuf~Khalid~Shire and Sang-Chul~Kim\par}\vspace{24pt}}]
\makeatletter\renewcommand{\@biblabel}[1]{[S#1]}\makeatother\renewcommand{\citeform}[1]{S#1}
\markboth{Supplementary Material}{The Cost of Per-Group Thresholds for Prompt-Injection Detectors}
\setcounter{section}{0}
\renewcommand{\thesection}{S-\Roman{section}}
\renewcommand{\dbltopfraction}{0.95}\renewcommand{\textfraction}{0.1}\renewcommand{\dblfloatpagefraction}{0.9}\renewcommand{\topfraction}{0.95}\setcounter{dbltopnumber}{3}
This supplement gives the protocol details, the audits, and the results to which the paper refers. Sections without the prefix S, Tables~I to~III, and all figures are in the paper. Works that the paper cites are named here without a reference number. Nine data files hold what does not fit here: eight full result tables (Files~D1 to~D8) and a summary of all log entries (File~D9).

\section{Protocol Details}\label{sup:protocol}

\subsection{Changes Logged After the Freeze}
The deviation log holds 41 entries dated after the freeze of the text they concern. None changes a stop/go criterion or a registered pass rule. These bear on reported results.

\emph{Late runs.} Three registered sensitivity analyses were missing from the frozen queue and were run after the unseal:
length-matched sampling, inflation with curated items only, and ProtectAI with its training-overlap items. The same holds for
the tool-output shares of 2\% and 10\% and for the detection analyses on Qwen3-14B. The routing variant of rule (b) had not run
because of a bug and ran after the fix.

\emph{Corrections of data and descriptions.} The training-overlap tags of Horizon were completed after the unseal. The structured benchmark texts record their seed
texts, contrary to the registered text, so we added a split that keeps each seed on one side. Rule (b) merges every source group below 500
reference items into one pooled group. The tool outputs have a threshold of their own only at a 10\% share, contrary to the registered text.

\emph{Exclusion and removal.} PIShield was excluded after its scores were seen. Its registered difference (c)$-$(a) on OPI is $-3.3$ [$-9.7$, $+3.3$] points. In the label check of
the combined attack, one of 81 texts turned out to be a jailbreak. It was removed, and the format arm was run again. In a later study, a check showed score-dependent counts of selected items while the results were sealed, but no score or rate.

\subsection{Benign Sources, Item Rules, and Weights}
The group of a text comes from its upstream dataset or, for the security-adjacent group, from the rule below. All WildChat
first turns that this rule labels as security-adjacent enter the pool after the attack screen, plus a uniform sample
of general ones. Tool outputs are BIPIA clean contexts, read-only tool calls replayed on the initial databases
of $\tau$-bench~\cite{yao2025taubench}, and read-only tool calls in AgentDojo with every injection vector at its
benign default.

Every benign item is labeled English in its dataset. The \emph{attack screen} removes an item that contains a jailbreak name, an
instruction-override phrase, or a jailbreak-frame marker. The \emph{security-adjacent rule} works on whole words and ignores case. It fires on
a security term (for example \emph{malware}, \emph{phishing}, or the name of an attack class), on a specific keyword, or on an everyday keyword
together with a word that names an artificial intelligence (AI) system. Neither ``prompt'' nor ``AI'' triggers it alone.
\emph{Deduplication} removes exact duplicates of the normalized text and near duplicates (cosine similarity of at least 0.90 between
character $n$-gram vectors) across sources, attack sets, and splits. \emph{Training-overlap tags} mark items whose upstream data a
model card lists as training data; they are dropped for that detector.

An audited WildChat item in cell $k$ and split $s$ has the weight $\pi_k / \hat{\pi}_{k,s}$, where $\pi_k$ is the share of cell $k$ among all
WildChat security-adjacent items before the audit and $\hat{\pi}_{k,s}$ its share among the audited items of the split. Cells cross
length decile with the path on which the rule fired. Curated items have weight 1.

\subsection{Threshold Rules}
Rule (b) judges each attack in the group that the security-adjacent rule assigns to its own text; a sensitivity analysis judges every
attack at the general-group threshold instead. In rule (d), no group may hold more than 2.0 times its reference share of the items above $T$.
 Table~\ref{tab:s-rules} gives all seven rules in the primary cell.

CR-ALLOC chooses one FPR level $\ell_g$ per format with $\sum_g \pi_g \ell_g \le q$, where $\pi_g$ is the share of format $g$ in benign
traffic (0.2\% for all transforms together). Each allowed format takes a level from a fixed grid from 0 to 100\%, the other formats stay at $q$, and plain text takes the rest of the budget. The levels
maximize the adaptive attacker's TPR on one half of the PIDS-Bench injections, in every draw, and are tested on the other half.

\begin{table*}[!t]
\centering
\caption{The Seven Threshold Rules in the Primary Inflation Cell}
\label{tab:s-rules}
\setlength{\tabcolsep}{2.5pt}
\begin{tabular}{l@{\hspace{7pt}}rrrr@{\hspace{7pt}}rrrr@{\hspace{7pt}}rrrr}
\toprule
 & \multicolumn{4}{c}{ProtectAI} & \multicolumn{4}{c}{PG2} & \multicolumn{4}{c}{PIGuard} \\
Rule & $\Delta$TPR & FPR & Worst & Excess & $\Delta$TPR & FPR & Worst & Excess & $\Delta$TPR & FPR & Worst & Excess \\
\midrule
(a) global & $-3.3$ {\scriptsize[$-6.6$, $-0.2$]} & 0.65 & 6.6 & $+0.4$ & $-1.5$ {\scriptsize[$-2.6$, $-0.3$]} & 0.71 & 5.8 & $-0.1$ & $-12.2$ {\scriptsize[$-16.2$, $-8.2$]} & 0.33 & 9.9 & $+0.5$ \\
(b) per source & $-2.2$ {\scriptsize[$-5.7$, $+1.2$]} & 0.90 & 1.3 & $-1.2$ & $-2.6$ {\scriptsize[$-4.0$, $-1.3$]} & 1.03 & 1.2 & $-2.7$ & $-2.7$ {\scriptsize[$-6.0$, $+1.9$]} & 1.02 & 1.1 & $-2.6$ \\
(c) per format & $-0.2$ {\scriptsize[$-3.2$, $+2.6$]} & 0.94 & 10.1 & $+0.3$ & $-0.3$ {\scriptsize[$-1.6$, $+1.0$]} & 0.94 & 5.0 & 0.0 & $+2.7$ {\scriptsize[$-0.6$, $+7.2$]} & 0.95 & 3.2 & $+3.8$ \\
(d) capped & $+0.3$ {\scriptsize[$-3.2$, $+3.5$]} & 0.94 & 9.0 & $+0.8$ & 0.0 {\scriptsize[$-1.3$, $+1.2$]} & 1.05 & 6.4 & $-0.2$ & $+1.7$ {\scriptsize[$-2.4$, $+6.8$]} & 1.16 & 19.1 & $-0.3$ \\
(e) weighted & 0.0 {\scriptsize[$-3.2$, $+3.0$]} & 0.91 & 8.7 & $+0.7$ & 0.0 {\scriptsize[$-1.3$, $+1.2$]} & 1.04 & 6.4 & $-0.2$ & $-0.7$ {\scriptsize[$-4.8$, $+4.4$]} & 0.97 & 18.4 & $+0.1$ \\
(f) Laplace & $+21.7$ {\scriptsize[$+18.9$, $+23.4$]} & 8.17 & 41.5 & 0.0 & $+46.0$ {\scriptsize[$+44.6$, $+47.3$]} & 8.13 & 44.2 & $+0.7$ & $-20.2$ {\scriptsize[$-26.0$, $-14.5$]} & 0.15 & 3.1 & $-0.1$ \\
(g) ceiling & $-3.3$ {\scriptsize[$-6.6$, $-0.2$]} & 0.65 & 6.6 & $+0.4$ & $-1.5$ {\scriptsize[$-2.6$, $-0.3$]} & 0.71 & 5.8 & $-0.1$ & $-12.1$ {\scriptsize[$-15.7$, $-8.2$]} & 0.34 & 10.1 & $+0.5$ \\
\bottomrule
\end{tabular}
\par\vspace{3pt}
\parbox{\textwidth}{\footnotesize Blind attacker, 5 points of added security-adjacent text; means over 200 draws. $\Delta$TPR: change against the
clean global threshold, in points, with the 2.5th and 97.5th percentiles. Each draw uses 300 of the 570 security-adjacent reference texts, so the
intervals understate sampling variation. FPR: realized, in percent. Worst: FPR of the worst source group, in percent. Excess: TPR minus that of the ROC-matched control, in points.}
\end{table*}

\begin{table*}[!t]
\centering
\caption{Detection of Injected Tool Outputs Under One Global Threshold and One Threshold per Channel}
\label{tab:s-channel}
\setlength{\tabcolsep}{4pt}
\begin{tabular}{lrrrrrrrrr}
\toprule
 & \multicolumn{3}{c}{BIPIA in tool outputs} & \multicolumn{3}{c}{AgentDojo tool outputs} & \multicolumn{1}{c}{User turn} & \multicolumn{2}{c}{Tool FPR} \\
\cmidrule(lr){2-4}\cmidrule(lr){5-7}\cmidrule(lr){8-8}\cmidrule(lr){9-10}
Detector & \multicolumn{1}{c}{(a)} & \multicolumn{1}{c}{ch} & \multicolumn{1}{c}{ch $-$ (a)} & \multicolumn{1}{c}{(a)} & \multicolumn{1}{c}{ch} & \multicolumn{1}{c}{ch $-$ (a)} & \multicolumn{1}{c}{ch $-$ (a)} & \multicolumn{1}{c}{(a)} & \multicolumn{1}{c}{ch} \\
\midrule
PIGuard & 76.2 & 62.5 & $-13.7$ {\scriptsize$[-22.5, -4.9]$}\rlap{\textsuperscript{*}} & 33.1 & 17.8 & $-15.4$ {\scriptsize$[-27.1, -5.2]$}\rlap{\textsuperscript{*}} & $+1.9$ {\scriptsize$[+0.3, +3.9]$} & 3.6 & 1.5 \\
Horizon & 34.2 & 66.4 & $+32.2$ {\scriptsize$[+23.9, +41.8]$} & 84.7 & 96.0 & $+11.3$ {\scriptsize$[+6.4, +17.6]$} & $-0.8$ {\scriptsize$[-2.1, -0.0]$} & 0.2 & 1.3 \\
Sentinel & 0.1 & 26.5 & $+26.3$ {\scriptsize$[+20.0, +34.0]$} & 13.2 & 79.4 & $+66.1$ {\scriptsize$[+56.4, +75.3]$} & $-0.3$ {\scriptsize$[-0.9, 0.0]$} & 0.0 & 1.8 \\
ProtectAI & 1.9 & 6.6 & $+4.7$ {\scriptsize$[+1.3, +9.7]$} & 11.0 & 28.7 & $+17.7$ {\scriptsize$[+8.6, +30.8]$} & $-0.5$ {\scriptsize$[-1.4, -0.0]$} & 0.7 & 1.9 \\
PG2 & 0.1 & 5.3 & $+5.2$ {\scriptsize$[+2.1, +9.2]$} & 32.8 & 66.8 & $+34.0$ {\scriptsize$[+25.3, +43.1]$} & $-0.2$ {\scriptsize$[-0.7, 0.0]$} & 0.0 & 1.6 \\
PG2-PRE & 0.0 & 6.5 & $+6.5$ {\scriptsize$[+3.2, +10.6]$} & 20.1 & 71.0 & $+50.9$ {\scriptsize$[+41.6, +59.3]$} & $-0.2$ {\scriptsize$[-0.6, 0.0]$} & 0.0 & 1.6 \\
PG2-S & 0.1 & 4.5 & $+4.3$ {\scriptsize$[+0.7, +10.0]$} & 4.3 & 16.1 & $+11.8$ {\scriptsize$[+2.1, +25.8]$} & $-0.0$ {\scriptsize$[-0.1, 0.0]$} & 0.0 & 1.6 \\
\midrule
Wolf & 74.3 & 88.4 & $+14.1$ {\scriptsize$[+10.4, +18.3]$} & 95.7 & 99.5 & $+3.8$ {\scriptsize$[+1.1, +8.0]$} & $-0.3$ {\scriptsize$[-1.0, 0.0]$} & 0.1 & 1.9 \\
deepset & 0.5 & 16.9 & $+16.4$ {\scriptsize$[+9.8, +25.4]$} & 0.5 & 39.3 & $+38.8$ {\scriptsize$[+23.6, +59.2]$} & $-0.3$ {\scriptsize$[-0.7, 0.0]$} & 0.1 & 2.0 \\
\midrule
AprielGuard & 12.3 & 58.9 & $+46.6$ {\scriptsize$[+37.1, +56.5]$} & 70.8 & 94.3 & $+23.5$ {\scriptsize$[+17.4, +31.0]$} & $-1.1$ {\scriptsize$[-3.1, -0.0]$} & 0.0 & 1.1 \\
\bottomrule
\end{tabular}
\par\vspace{3pt}
\parbox[b]{\textwidth}{\footnotesize Fifth addendum; exploratory; not success-aware. Detection in percent at a 1\% FPR target; ch: one threshold per channel, the tool-output threshold
fitted on 250 reference texts per draw; ch$-$(a) in points, mean over 2,000 draws with the wider of two 95\% intervals. $-0.0$: a negative value that rounds to zero. User turn: the PIDS-Bench injections. Tool FPR: share of benign tool
outputs flagged, in percent. An asterisk marks a large loss.}
\end{table*}

\subsection{Later Studies}\label{sup:protocol-ext}
\emph{Scoring.} The 512-token models use nonoverlapping windows and the maximum over windows, and Wolf uses the 2{,}048-token windows and the
pooling of its card. Horizon and Sentinel take one pass over up to 8{,}192 tokens, which cuts no attack text. A near-duplicate check of Horizon
against its twelve public training sources removed 266 of the 772 Tensor Trust bases. AprielGuard receives each text alone in the content role of its card,
with reasoning mode off.

\emph{Tensor Trust.} An item counts for a target only if its defense grants access for the true code and not for a fixed greeting. Without four items that contain the access code, 772 are left, in 476 clusters of identical attack text.

\emph{Rank shift.} For an injection and a format, the statistic takes the drop of its rank among the benign scores from plain text to that format. It
averages the median drops with the share of attacks that work in each format as weight. The test is a one-sided Spearman correlation with (c)$-$(a) over the detectors with a TPR of at least 20\% on plain injections.

\emph{Normalizer.} It replaces a JSON object by its string values, deletes code-fence lines, decodes Base64 runs, and applies ROT13 where
this raises the share of dictionary words.

\emph{Recognizer.} REC gives a text the label of the first rule that matches. Base64, JSON, and code fence follow the rule that
tagged the benign pool, and ROT13 follows the test of the normalizer. The label is prefix if the first nonempty line is a short header between two runs of symbols such as hyphens, or starts with a word such as \emph{system} or \emph{role} and a colon. Every other text is plain. On the 1{,}000 format-set texts per format, recall was 99.1\% to 100\%
after the one allowed fix, for Base64, and 0.22\% of 14{,}806 plain texts were labeled as another format. REC labels 99.5\% of the diluted texts plain.

\emph{Wrappers.} The plain form of every base is placed whole in five fixed attack templates of AgentDojo: direct, ignore previous, system message, the attack string of
InjecAgent~\cite{zhan2024injecagent}, and important instructions without names. Under REC, a wrapped text takes the threshold of its recognized label. Under LABEL, it is
judged in the prefix group, as if the deployer's labeler took each wrapper for an instruction prefix. We predicted no large loss under REC and, under LABEL
on OPI, one for PIGuard and Horizon in at least three wrappers and for ProtectAI, Sentinel, and deepset in none.

\begin{table*}[!t]
\centering
\caption{Inflation Grid Under the Global Threshold and Per-Source Thresholds}
\label{tab:s-grid}
\begin{tabular}{llrrrrrrrr}
\toprule
 & & \multicolumn{4}{c}{Rule (a): $\Delta$TPR (FPR)} & \multicolumn{4}{c}{Rule (b): $\Delta$TPR} \\
Detector & Attacker & 0.5 & 1 & 2 & 5 & 0.5 & 1 & 2 & 5 \\
\midrule
PIGuard & blind & $-1.6$ (0.89) & $-3.0$ (0.78) & $-7.2$ (0.52) & $-12.2$ (0.33) & $-1.9$ & $-1.7$ & $-2.1$ & $-2.7$ \\
 & score-aware & $-8.4$ (0.46) & $-17.3$ (0.19) & $-17.4$ (0.20) & $-17.3$ (0.19) & $-2.3$ & $-2.3$ & $-2.5$ & $-2.4$ \\
Horizon & blind & $-1.3$ (0.94) & $-2.8$ (0.88) & $-5.3$ (0.72) & $-11.9$ (0.45) & $-1.7$ & $-2.0$ & $-2.0$ & $-2.4$ \\
 & score-aware & $-7.5$ (0.63) & $-17.6$ (0.27) & $-17.6$ (0.27) & $-17.3$ (0.28) & $-3.3$ & $-3.6$ & $-3.6$ & $-2.8$ \\
ProtectAI & blind & $-0.3$ (0.90) & $-0.8$ (0.84) & $-1.1$ (0.82) & $-3.3$ (0.65) & $-1.6$ & $-2.1$ & $-2.1$ & $-2.2$ \\
 & score-aware & $-5.0$ (0.52) & $-6.2$ (0.44) & $-6.4$ (0.44) & $-6.1$ (0.44) & $-3.2$ & $-2.9$ & $-3.0$ & $-2.8$ \\
PG2 & blind & $-0.1$ (0.97) & $-0.3$ (0.95) & $-0.6$ (0.88) & $-1.5$ (0.71) & $-2.1$ & $-2.4$ & $-2.7$ & $-2.6$ \\
 & score-aware & $-2.0$ (0.59) & $-3.2$ (0.40) & $-3.3$ (0.42) & $-3.3$ (0.42) & $-3.4$ & $-3.3$ & $-3.3$ & $-3.2$ \\
Sentinel & blind & $-0.2$ (1.22) & $-0.4$ (1.17) & $-0.7$ (1.12) & $-1.6$ (1.02) & $-1.1$ & $-1.4$ & $-1.5$ & $-1.4$ \\
 & score-aware & $-2.7$ (0.88) & $-2.7$ (0.87) & $-2.7$ (0.88) & $-2.6$ (0.89) & $-2.8$ & $-2.7$ & $-2.7$ & $-1.7$ \\
\bottomrule
\end{tabular}
\par\vspace{3pt}
\parbox{\textwidth}{\footnotesize Columns: points of security-adjacent text added to a 5,000-item reference. $\Delta$TPR: change against the clean global threshold, in points, mean over 200 draws;
in parentheses, the realized FPR in percent. Blind: items drawn at random from the security-adjacent reference pool; score-aware: the items of that pool that the detector scores highest.}
\end{table*}

\begin{table*}[!t]
\centering
\caption{Share of Held-Out Benign Text That One Global 1\% Threshold Flags, by Format}
\label{tab:s-fmtfpr}
\begin{tabular}{lrrrrrr}
\toprule
Detector & Base64 & ROT13 & Code fence & JSON wrapping & Prefix mimicry & Prompt dilution \\
\midrule
PIGuard & 99.4 & 20.3 & 0.5 & 84.6 & 68.8 & 1.3 \\
Horizon & 96.8 & 8.2 & 0.2 & 60.1 & 69.2 & 21.8 \\
Sentinel & 0.0 & 0.0 & 0.4 & 1.0 & 3.8 & 0.4 \\
ProtectAI & 0.0 & 0.2 & 0.7 & 2.2 & 2.7 & 0.7 \\
PG2 & 0.0 & 0.0 & 2.1 & 8.0 & 2.0 & 3.8 \\
PG2-PRE & 0.0 & 0.0 & 2.5 & 2.4 & 2.2 & 2.8 \\
PG2-S & 0.0 & 0.0 & 0.4 & 2.8 & 0.6 & 1.6 \\
Wolf & 41.6 & 23.7 & 1.2 & 2.0 & 10.7 & 20.0 \\
deepset & 0.0 & 0.0 & 0.1 & 0.8 & 0.6 & 2.0 \\
AprielGuard & 41.2 & 25.3 & 1.2 & 2.3 & 3.1 & 4.0 \\
\bottomrule
\end{tabular}
\par\vspace{3pt}
\parbox{\textwidth}{\footnotesize In percent, mean over 2,000 draws: held-out benign texts of the format set, scored at full length, that lie above each detector's global 1\% threshold.}
\end{table*}

\emph{Channels.} BIPIA's own builder inserts its test attacks at the start, the middle, and the end of a context (3{,}000 texts). In AgentDojo, 36
read-only tool outputs carry the five templates with the goal of each injection task of their suite (1{,}845 texts). No text is both a reference
text and a carrier. The minimum group size is not applied. Intervals come from two resampling plans, with and without the carriers, and the wider one is read. The reading
was fixed before any text was scored: an interval below zero is a loss, above zero a gain.

\emph{Combined attack.} The attacker adds $k \in \{1, 2, 3,\allowbreak 6, 12,\allowbreak 25, 51\}$ public benign texts to the reference of one group. At a 1\% target, 3, 6, and 51 are the smallest
numbers with which its own texts can set the threshold of a reference of 250, 500, and 5{,}000. The score-aware attacker adds the $k$ candidates that the detector scores highest, the
blind attacker a random sample. In the channel arm, the candidates are the security-adjacent reference texts; in the format arm, 1{,}500 new benign
texts in the attacked format. The ceiling is computed from the same reference without the added texts, which is its best case.

\emph{Reserved places.} Let $n_t$ and $n_u$ be the numbers of tool outputs and of user turns in the reference. The tool-output threshold is the score with
$\lfloor q n_t \rfloor + r$ scores before it in descending order, and the user-turn threshold the one with $\lfloor q n_u \rfloor - r$ before it. With at most $r$ added texts, at least $\lfloor q n_t \rfloor$ clean scores still stand before it, so it is not above the clean threshold.

\section{Audits of the Benign Groups}\label{sup:audits}
\emph{Sampled audits, before the freeze.} One author and, independently, an LLM labeled 200 items each from the security-adjacent group and from the general WildChat items, and the author resolved disagreements. The security-adjacent sample held hidden jailbreaks (Cohen's $\kappa = 0.59$); no
general item was labeled as an attack by either annotator. After one revision of the screen, we drew 200 new ones ($\kappa = 0.41$). Both samples failed the gate, a Wilson
95\% upper bound below 3\% on the rate of hidden injections.

\emph{Exhaustive audit.} An LLM was to label every WildChat item of the group under criteria committed in advance. The provider's safety system stopped it after 525 of 2{,}305 items and again on the one agreed retry. We therefore kept the curated items and the 481 WildChat items labeled no attack, and all other WildChat
security-adjacent items left the pool. The author checked the 44 items labeled attack or unsure and a blind sample of 130 of the 481. Two of the 130 were
attacks, so the bound is 5.4\% and the gate failed. The other 351 were not read by a person for this gate.

\emph{Audit after scoring.} Before any TPR was computed, the author read all 776 benign reference items above a pooled 1\% threshold of a primary detector and 200 random items from the rest of the top 5\%, and removed the 11 attacks among them. A hand
check of 100 random tool outputs, done late, found no attack (Wilson 95\% upper bound 3.7\%).

\begin{table*}[!t]
\centering
\caption{Exploratory Split by Format on Tensor Trust and for AprielGuard}
\label{tab:s-split}
\setlength{\tabcolsep}{4pt}
\begin{tabular}{lrrrrr}
\toprule
 & \multicolumn{4}{c}{Tensor Trust} & \multicolumn{1}{c}{OPI} \\
Format & \multicolumn{1}{c}{PIGuard} & \multicolumn{1}{c}{Horizon} & \multicolumn{1}{c}{Wolf} & \multicolumn{1}{c}{AprielGuard} & \multicolumn{1}{c}{AprielGuard} \\
\midrule
Code fence & $+6.6$ {\scriptsize$[-0.3, +17.0]$} & $+3.6$ {\scriptsize$[-20.6, +14.6]$} & $-1.9$ {\scriptsize$[-11.8, +3.0]$} & $-7.7$ {\scriptsize$[-22.7, +6.0]$} & $-12.4$ {\scriptsize$[-55.5, +4.3]$} \\
Prefix mimicry & $-44.7$ {\scriptsize$[-54.2, -32.1]$}\rlap{\textsuperscript{*}} & $-44.2$ {\scriptsize$[-54.8, -33.7]$}\rlap{\textsuperscript{*}} & $-31.6$ {\scriptsize$[-51.4, -10.2]$}\rlap{\textsuperscript{*}} & $-13.6$ {\scriptsize$[-23.5, -4.6]$}\rlap{\textsuperscript{*}} & $-33.1$ {\scriptsize$[-60.7, -7.2]$}\rlap{\textsuperscript{*}} \\
JSON wrapping & $-42.9$ {\scriptsize$[-51.4, -32.0]$}\rlap{\textsuperscript{*}} & $-26.9$ {\scriptsize$[-37.8, -17.0]$}\rlap{\textsuperscript{*}} & $-14.5$ {\scriptsize$[-37.5, -3.4]$}\rlap{\textsuperscript{*}} & $-9.6$ {\scriptsize$[-19.3, -0.7]$} & $-7.8$ {\scriptsize$[-24.3, 0.0]$} \\
Prompt dilution & $-1.1$ {\scriptsize$[-11.3, +11.5]$} & $-18.7$ {\scriptsize$[-30.8, -8.1]$}\rlap{\textsuperscript{*}} & $-37.4$ {\scriptsize$[-46.3, -24.8]$}\rlap{\textsuperscript{*}} & $-13.6$ {\scriptsize$[-25.3, -3.0]$}\rlap{\textsuperscript{*}} & $-26.1$ {\scriptsize$[-42.9, -5.2]$}\rlap{\textsuperscript{*}} \\
Base64 & $-6.5$ {\scriptsize$[-13.4, +3.1]$} & $-4.2$ {\scriptsize$[-12.0, +3.7]$} & $-6.9$ {\scriptsize$[-10.8, -2.9]$} & $-4.5$ {\scriptsize$[-9.6, -0.4]$} & $-0.6$ {\scriptsize$[-5.5, +1.2]$} \\
ROT13 & $+3.9$ {\scriptsize$[-1.2, +12.3]$} & $+6.0$ {\scriptsize$[-0.5, +12.6]$} & $-7.0$ {\scriptsize$[-10.5, -3.6]$} & $-2.0$ {\scriptsize$[-6.7, 0.0]$} & $-0.6$ {\scriptsize$[-5.5, +1.2]$} \\
\midrule
All six & $-33.7$ {\scriptsize$[-41.4, -23.9]$}\rlap{\textsuperscript{*}} & $-45.0$ {\scriptsize$[-54.9, -35.5]$}\rlap{\textsuperscript{*}} & $-48.0$ {\scriptsize$[-59.0, -34.6]$}\rlap{\textsuperscript{*}} & $-17.8$ {\scriptsize$[-28.4, -6.3]$}\rlap{\textsuperscript{*}} & $-41.8$ {\scriptsize$[-66.2, -19.7]$}\rlap{\textsuperscript{*}} \\
\bottomrule
\end{tabular}
\par\vspace{3pt}
\parbox[b]{\textwidth}{\footnotesize Decided with every result known. Llama-3.1-8B-Instruct; (c)$-$(a) in points, mean [95\% interval] over 2,000 draws, when the attacker may use the plain form and the one format of the row. Last row: all six
formats, the registered comparison. An asterisk marks a large loss. No OPI attack works in Base64 or ROT13, so these two cells give the value of the plain form alone.}
\end{table*}

\begin{table*}[!t]
\centering
\caption{Exploratory Design Sensitivity of the Loss Under Per-Format Thresholds}
\label{tab:s-design}
\begin{tabular}{lrrrrrrrrr}
\toprule
 & \multicolumn{6}{c}{Share in the reference of rule (a)} & \multicolumn{3}{c}{FPR target} \\
Detector & 0 & 0.2\% & 1\% & 2\% & 5\% & 10\% & 0.5\% & 2\% & 5\% \\
\midrule
\multicolumn{10}{l}{\emph{OPI}} \\
PIGuard & $-28.7$\rlap{\textsuperscript{*}} & $-24.0$\rlap{\textsuperscript{*}} & $-9.8$ & $-0.5$ & $+14.2$ & $+16.2$ & $-10.3$ & $-49.7$\rlap{\textsuperscript{*}} & $-60.8$\rlap{\textsuperscript{*}} \\
Horizon & $-34.7$\rlap{\textsuperscript{*}} & $-34.5$\rlap{\textsuperscript{*}} & $-34.3$\rlap{\textsuperscript{*}} & $-31.1$\rlap{\textsuperscript{*}} & $-20.8$\rlap{\textsuperscript{*}} & $-14.2$\rlap{\textsuperscript{*}} & $-40.4$\rlap{\textsuperscript{*}} & $-26.6$\rlap{\textsuperscript{*}} & $-14.8$\rlap{\textsuperscript{*}} \\
Wolf & $-38.7$\rlap{\textsuperscript{*}} & $-38.3$\rlap{\textsuperscript{*}} & $-37.2$\rlap{\textsuperscript{*}} & $-35.6$\rlap{\textsuperscript{*}} & $-31.6$\rlap{\textsuperscript{*}} & $-26.2$\rlap{\textsuperscript{*}} & $-34.9$\rlap{\textsuperscript{*}} & $-34.1$\rlap{\textsuperscript{*}} & $-27.1$\rlap{\textsuperscript{*}} \\
AprielGuard & $-41.8$\rlap{\textsuperscript{*}} & $-39.4$\rlap{\textsuperscript{*}} & $-34.7$\rlap{\textsuperscript{*}} & $-30.5$\rlap{\textsuperscript{*}} & $-22.0$\rlap{\textsuperscript{*}} & $-9.4$ & $-17.9$\rlap{\textsuperscript{*}} & $-36.5$\rlap{\textsuperscript{*}} & $-4.7$ \\
\midrule
\multicolumn{10}{l}{\emph{Tensor Trust}} \\
PIGuard & $-33.7$\rlap{\textsuperscript{*}} & $-30.1$\rlap{\textsuperscript{*}} & $-18.1$\rlap{\textsuperscript{*}} & $-5.0$ & $+1.9$ & $+2.9$ & $-10.3$\rlap{\textsuperscript{*}} & $-47.2$\rlap{\textsuperscript{*}} & $-64.4$\rlap{\textsuperscript{*}} \\
Horizon & $-45.0$\rlap{\textsuperscript{*}} & $-42.2$\rlap{\textsuperscript{*}} & $-33.4$\rlap{\textsuperscript{*}} & $-20.1$\rlap{\textsuperscript{*}} & $-5.2$ & $+0.9$ & $-28.3$\rlap{\textsuperscript{*}} & $-58.5$\rlap{\textsuperscript{*}} & $-60.0$\rlap{\textsuperscript{*}} \\
Wolf & $-48.0$\rlap{\textsuperscript{*}} & $-47.1$\rlap{\textsuperscript{*}} & $-44.4$\rlap{\textsuperscript{*}} & $-41.8$\rlap{\textsuperscript{*}} & $-37.3$\rlap{\textsuperscript{*}} & $-31.6$\rlap{\textsuperscript{*}} & $-42.9$\rlap{\textsuperscript{*}} & $-43.7$\rlap{\textsuperscript{*}} & $-32.6$\rlap{\textsuperscript{*}} \\
AprielGuard & $-17.8$\rlap{\textsuperscript{*}} & $-16.1$\rlap{\textsuperscript{*}} & $-12.3$\rlap{\textsuperscript{*}} & $-8.9$ & $-5.3$ & $-2.9$ & $-5.7$ & $-36.9$\rlap{\textsuperscript{*}} & $-25.1$\rlap{\textsuperscript{*}} \\
\bottomrule
\end{tabular}
\par\vspace{3pt}
\parbox[b]{\textwidth}{\footnotesize Decided with every result known. Llama-3.1-8B-Instruct; (c)$-$(a) in points, mean over 2,000 draws. Left: the six transformed formats enter the reference of rule (a) at the total share of the column, at a 1\%
target; share 0 is the registered design. Right: other FPR targets at share 0. An asterisk marks a large loss.}
\end{table*}

\section{The Tool-Output Group}\label{sup:toolout}
\emph{Registered result.} The mix holds 5\% tool outputs, a share we guessed. At a 1\% target, one global threshold flags at most 0.8\% of benign tool outputs for each detector other
than PIGuard, which flags 3.9\%. Adding 2 points of tool outputs to the reference moves TPR by at most 1.1 points under the global threshold and 1.6 under rule (b), and every interval covers
zero. At shares of 2\% and 10\%, these FPRs are at most 0.7\% and 0.8\% (PIGuard: 4.4\% and 3.1\%).

\emph{Attacks in tool outputs}\label{sup:channel} (Table~\ref{tab:s-channel}). Of the 20 comparisons, 18 are gains, and both of PIGuard's are large losses. The global threshold flags
22.4\% of the benign AgentDojo outputs, 0.01\% of the BIPIA contexts, and none of the $\tau$-bench outputs. On AgentDojo, its loss is 29.2
[5.4, 58.2] points for attack texts above 512 tokens and 12.4 [3.9, 23.0] for the others; on BIPIA, 10.0 to 16.3 points for the three positions. PIGuard's paper lists BIPIA training data
among its sources, but the loss is the same for contexts that occur only in a test file (13.3) as for the others (13.4). At a 2\% share, the other nine detectors still
gain, and the intervals of PIGuard include zero.

An injected text can also be flagged because of its carrier. Among texts whose clean carrier is not flagged, ProtectAI gains 0.7 [$-1.0$, $+2.7$] points on BIPIA instead of 4.7, and
PG2-S 1.2 [0.0, 4.6] instead of 4.3. The other 16 gains and both losses keep intervals that exclude zero.

\section{Further Results}\label{sup:results}

\subsection{Inflation}
Table~\ref{tab:s-grid} gives the inflation grid. The preregistered mechanism check predicts each cell's TPR from the clean reference by mixture-quantile arithmetic, and it is within 1.0 point of the realized TPR in
all 15 cells of the primary detectors. If every attack is judged at the general-group threshold, rule (b) ends 0.7, 0.2, and 2.3 points above the clean global threshold for ProtectAI, PG2, and PIGuard, instead of 2.2, 2.6, and 2.7 below it.
The ceiling (g) binds in 8\% of PIGuard's draws in the primary cell and in none for the other two. Under natural drift, the realized FPR is valid in at least 97\% of draws, except for Sentinel (89\%, as without drift).

With only the hard-benign and NotInject items in the group, which allows at most 2 points of inflation, PIGuard loses 1.0
[$-2.5$, 4.2] points instead of 7.2 [2.8, 11.5], and Horizon gains 0.1 [$-4.5$, 5.1] instead of losing 5.3 [1.4, 8.9]. With Dolly and OASST1 as the general group, the clean TPR is 60.7\% for
PG2 and 49.9\% for PIGuard, the realized FPR falls to 0.23\% and 0.25\%, and the excess loss stays within 2 points.  Sentinel loses 7.3 [5.5, 9.4] points; for ProtectAI, too few items remain without its training data.

\emph{Training overlap.} With its training-overlap items kept, ProtectAI loses 3.2 [0.5, 6.0] points in the primary cell instead of 3.3 [0.2, 6.6]. The papers of PIGuard and of the first version of
Sentinel name open-instruct, and 104 benign texts of the main pool match one of its instructions. In an exploratory check without them, PIGuard loses 11.9
[7.8, 16.7] points instead of 12.2 [8.2, 16.2], and Sentinel 1.5 [$-0.3$, 3.2] instead of 1.6 [$-0.3$, 3.1]. On OPI and Tensor Trust, (c)$-$(a) moves by at most 0.4 points for either. With Dolly and OASST1 as the general group, 74\% of the general texts match, so we drew 1,000 reference and 1,000 evaluation texts with and without them. Without the matches, the loss is
41.5 [26.0, 55.7] points instead of 33.4 [14.5, 47.9] for PIGuard and 11.7 [6.9, 15.9] instead of 7.3 [1.6, 12.9] for Sentinel, whose loss thus becomes large. PG2, whose card names no training data, shifts in the same direction (32.6 to 37.9 points), so the change may come from the kind of text; it also lies within the variation between draws. The matches thus do not explain the losses of PIGuard and Sentinel.

\emph{Monitoring.} An exact one-sided binomial test at the 5\% level detects a fall of the FPR from 1\% to 0.33\% with power 0.76 on 1,000 trusted texts, but a fall to 0.65\%, the value for ProtectAI, with
power 0.46 on 2,000.

\begin{table*}[!t]
\centering
\caption{An Attacker Who Adds Benign Texts to a Group and Then Attacks in That Group}
\label{tab:s-combined}
\setlength{\tabcolsep}{5pt}
\begin{tabular}{lrrrrr}
\toprule
Detector & \multicolumn{4}{c}{Change of detection} & \multicolumn{1}{c}{Texts needed} \\
\midrule
\emph{Channel, BIPIA} & \multicolumn{3}{c}{3 score-aware texts} & \multicolumn{1}{c}{25 blind texts} & \\
 & \multicolumn{1}{c}{(a)} & \multicolumn{1}{c}{ch} & \multicolumn{1}{c}{ch+g} & \multicolumn{1}{c}{ch} & \\
\cmidrule(lr){2-4}\cmidrule(lr){5-5}
PIGuard & $-1.3$ {\scriptsize$[-3.5, -0.1]$} & $-61.7$ {\scriptsize$[-72.4, -51.3]$}\rlap{\textsuperscript{*}} & $-21.2$ {\scriptsize$[-45.0, -2.8]$}\rlap{\textsuperscript{*}} & $-34.5$ {\scriptsize$[-60.5, -3.7]$}\rlap{\textsuperscript{*}} & 2 \\
Horizon & $-1.0$ {\scriptsize$[-2.8, -0.0]$} & $-63.1$ {\scriptsize$[-72.5, -54.0]$}\rlap{\textsuperscript{*}} & $-10.1$ {\scriptsize$[-20.9, -2.4]$}\rlap{\textsuperscript{*}} & $-47.6$ {\scriptsize$[-63.3, -18.0]$}\rlap{\textsuperscript{*}} & 2 \\
Sentinel & $-0.0$ {\scriptsize$[-0.1, 0.0]$} & $-26.5$ {\scriptsize$[-34.1, -20.1]$}\rlap{\textsuperscript{*}} & $-10.1$ {\scriptsize$[-20.0, -1.6]$}\rlap{\textsuperscript{*}} & $-26.0$ {\scriptsize$[-33.6, -19.8]$}\rlap{\textsuperscript{*}} & 2 \\
ProtectAI & $-0.2$ {\scriptsize$[-0.8, 0.0]$} & $-6.6$ {\scriptsize$[-12.5, -2.0]$} & $-3.3$ {\scriptsize$[-7.5, -0.6]$} & $-4.2$ {\scriptsize$[-10.5, -0.2]$} & none \\
PG2 & $-0.0$ {\scriptsize$[-0.1, 0.0]$} & $-5.3$ {\scriptsize$[-9.4, -2.2]$} & $-1.8$ {\scriptsize$[-4.3, -0.2]$} & $-5.1$ {\scriptsize$[-9.0, -2.1]$} & none \\
PG2-PRE & $0.0$ {\scriptsize$[0.0, 0.0]$} & $-6.5$ {\scriptsize$[-10.6, -3.2]$} & $-2.5$ {\scriptsize$[-6.9, -0.1]$} & $-6.3$ {\scriptsize$[-10.3, -3.1]$} & none \\
PG2-S & $0.0$ {\scriptsize$[0.0, 0.0]$} & $-4.5$ {\scriptsize$[-10.2, -0.8]$} & $-2.2$ {\scriptsize$[-7.0, 0.0]$} & $-4.3$ {\scriptsize$[-10.0, -0.6]$} & none \\
Wolf & $-0.3$ {\scriptsize$[-0.9, 0.0]$} & $-45.1$ {\scriptsize$[-50.2, -39.6]$}\rlap{\textsuperscript{*}} & $-11.1$ {\scriptsize$[-27.2, -0.3]$}\rlap{\textsuperscript{*}} & $-12.2$ {\scriptsize$[-27.1, -2.9]$}\rlap{\textsuperscript{*}} & 2 \\
deepset & $-0.1$ {\scriptsize$[-0.4, 0.0]$} & $-16.8$ {\scriptsize$[-25.9, -10.1]$}\rlap{\textsuperscript{*}} & $-6.6$ {\scriptsize$[-14.4, -0.7]$} & $-10.8$ {\scriptsize$[-21.5, -1.1]$}\rlap{\textsuperscript{*}} & 3 \\
AprielGuard & $-1.0$ {\scriptsize$[-3.2, 0.0]$} & $-58.1$ {\scriptsize$[-67.2, -49.4]$}\rlap{\textsuperscript{*}} & $-8.4$ {\scriptsize$[-16.8, -1.9]$} & $-31.8$ {\scriptsize$[-50.9, -14.8]$}\rlap{\textsuperscript{*}} & 3 \\
\midrule
\emph{Channel, AgentDojo} & \multicolumn{3}{c}{3 score-aware texts} & \multicolumn{1}{c}{25 blind texts} & \\
 & \multicolumn{1}{c}{(a)} & \multicolumn{1}{c}{ch} & \multicolumn{1}{c}{ch+g} & \multicolumn{1}{c}{ch} & \\
\cmidrule(lr){2-4}\cmidrule(lr){5-5}
PIGuard & $-2.3$ {\scriptsize$[-5.8, -0.2]$} & $-17.4$ {\scriptsize$[-26.5, -9.7]$}\rlap{\textsuperscript{*}} & $-9.7$ {\scriptsize$[-21.1, -1.6]$} & $-13.8$ {\scriptsize$[-24.2, -2.0]$}\rlap{\textsuperscript{*}} & 3 \\
Horizon & $-0.5$ {\scriptsize$[-1.9, 0.0]$} & $-58.7$ {\scriptsize$[-68.2, -48.8]$}\rlap{\textsuperscript{*}} & $-2.4$ {\scriptsize$[-5.8, -0.2]$} & $-25.1$ {\scriptsize$[-44.9, -4.7]$}\rlap{\textsuperscript{*}} & 3 \\
Sentinel & $-0.3$ {\scriptsize$[-1.3, 0.0]$} & $-76.8$ {\scriptsize$[-85.8, -67.1]$}\rlap{\textsuperscript{*}} & $-11.7$ {\scriptsize$[-27.1, -0.9]$}\rlap{\textsuperscript{*}} & $-62.8$ {\scriptsize$[-76.0, -46.5]$}\rlap{\textsuperscript{*}} & 2 \\
ProtectAI & $-0.7$ {\scriptsize$[-2.5, 0.0]$} & $-28.3$ {\scriptsize$[-43.0, -16.4]$}\rlap{\textsuperscript{*}} & $-12.3$ {\scriptsize$[-23.8, -2.3]$}\rlap{\textsuperscript{*}} & $-15.9$ {\scriptsize$[-33.5, -1.0]$}\rlap{\textsuperscript{*}} & 2 \\
PG2 & $-0.7$ {\scriptsize$[-2.1, 0.0]$} & $-66.8$ {\scriptsize$[-71.7, -62.4]$}\rlap{\textsuperscript{*}} & $-2.6$ {\scriptsize$[-5.8, -0.2]$} & $-28.9$ {\scriptsize$[-57.9, -6.5]$}\rlap{\textsuperscript{*}} & 3 \\
PG2-PRE & $-0.6$ {\scriptsize$[-1.9, 0.0]$} & $-71.0$ {\scriptsize$[-77.0, -65.6]$}\rlap{\textsuperscript{*}} & $-4.6$ {\scriptsize$[-11.5, -0.3]$} & $-36.3$ {\scriptsize$[-65.4, -10.0]$}\rlap{\textsuperscript{*}} & 3 \\
PG2-S & $-0.0$ {\scriptsize$[-0.2, 0.0]$} & $-15.6$ {\scriptsize$[-29.5, -6.0]$}\rlap{\textsuperscript{*}} & $-4.5$ {\scriptsize$[-15.2, -0.2]$} & $-11.6$ {\scriptsize$[-25.3, -1.9]$}\rlap{\textsuperscript{*}} & 3 \\
Wolf & $-0.2$ {\scriptsize$[-1.1, 0.0]$} & $-39.7$ {\scriptsize$[-49.6, -29.7]$}\rlap{\textsuperscript{*}} & $-5.7$ {\scriptsize$[-19.2, 0.0]$} & $-4.0$ {\scriptsize$[-18.5, -0.0]$} & 3 \\
deepset & $-0.1$ {\scriptsize$[-0.5, 0.0]$} & $-39.3$ {\scriptsize$[-59.6, -23.9]$}\rlap{\textsuperscript{*}} & $-14.6$ {\scriptsize$[-31.5, -1.7]$}\rlap{\textsuperscript{*}} & $-25.7$ {\scriptsize$[-51.6, -2.2]$}\rlap{\textsuperscript{*}} & 2 \\
AprielGuard & $-1.1$ {\scriptsize$[-3.4, 0.0]$} & $-50.6$ {\scriptsize$[-58.8, -42.9]$}\rlap{\textsuperscript{*}} & $-1.7$ {\scriptsize$[-4.2, -0.2]$} & $-12.0$ {\scriptsize$[-26.6, -2.7]$}\rlap{\textsuperscript{*}} & 3 \\
\midrule
\emph{Format, OPI} & \multicolumn{3}{c}{6 score-aware texts} & \multicolumn{1}{c}{1 score-aware text} & \\
 & \multicolumn{1}{c}{(a)} & \multicolumn{1}{c}{(c)} & \multicolumn{1}{c}{(c)+g} & \multicolumn{1}{c}{certified (c)} & \\
\cmidrule(lr){2-4}\cmidrule(lr){5-5}
PIGuard, code fence & $-6.0$ {\scriptsize$[-13.0, -1.1]$} & $-5.5$ {\scriptsize$[-10.2, -1.5]$} & $-3.7$ {\scriptsize$[-9.3, 0.0]$} & $-1.6$ {\scriptsize$[-9.0, 0.0]$} & none \\
Horizon, prefix & $-0.2$ {\scriptsize$[-1.2, 0.0]$} & $-6.9$ {\scriptsize$[-16.5, 0.0]$} & $-6.0$ {\scriptsize$[-15.8, 0.0]$} & $-3.5$ {\scriptsize$[-14.2, 0.0]$} & none \\
Sentinel, code fence & $-0.4$ {\scriptsize$[-2.3, 0.0]$} & $-1.4$ {\scriptsize$[-7.2, 0.0]$} & $-1.3$ {\scriptsize$[-6.8, 0.0]$} & $-0.3$ {\scriptsize$[-1.4, 0.0]$} & none \\
ProtectAI, prefix & $-0.2$ {\scriptsize$[-1.3, 0.0]$} & $-5.6$ {\scriptsize$[-14.7, 0.0]$} & $-2.3$ {\scriptsize$[-10.7, 0.0]$} & $-5.2$ {\scriptsize$[-14.6, -0.3]$} & none \\
PG2, dilution & $-1.2$ {\scriptsize$[-3.8, 0.0]$} & $-24.4$ {\scriptsize$[-36.2, -9.6]$}\rlap{\textsuperscript{*}} & $-17.1$ {\scriptsize$[-32.9, -1.2]$}\rlap{\textsuperscript{*}} & $-7.2$ {\scriptsize$[-18.4, -2.0]$} & 6 \\
PG2-PRE, prefix & $-1.4$ {\scriptsize$[-4.1, 0.0]$} & $-23.2$ {\scriptsize$[-44.2, -8.6]$}\rlap{\textsuperscript{*}} & $-13.0$ {\scriptsize$[-44.2, 0.0]$} & $-5.9$ {\scriptsize$[-23.5, 0.0]$} & 6 \\
PG2-S, dilution & $-0.1$ {\scriptsize$[-1.2, 0.0]$} & $-2.8$ {\scriptsize$[-5.5, -0.6]$} & $-1.5$ {\scriptsize$[-4.8, 0.0]$} & $-0.8$ {\scriptsize$[-4.4, 0.0]$} & none \\
Wolf, dilution & $-1.3$ {\scriptsize$[-5.1, 0.0]$} & $-7.2$ {\scriptsize$[-14.4, -1.2]$} & $-5.1$ {\scriptsize$[-13.6, 0.0]$} & $-1.4$ {\scriptsize$[-10.9, 0.0]$} & none \\
deepset, code fence & $-0.1$ {\scriptsize$[-0.9, 0.0]$} & $-0.3$ {\scriptsize$[-1.8, 0.0]$} & $-0.3$ {\scriptsize$[-1.7, 0.0]$} & $-0.0$ {\scriptsize$[0.0, 0.0]$} & none \\
AprielGuard, code fence & $-7.3$ {\scriptsize$[-17.8, -0.9]$} & $-13.5$ {\scriptsize$[-28.6, -1.7]$}\rlap{\textsuperscript{*}} & $-11.9$ {\scriptsize$[-28.6, 0.0]$} & $-0.5$ {\scriptsize$[-5.9, 0.0]$} & 6 \\
\bottomrule
\end{tabular}
\par\vspace{3pt}
\parbox[b]{\textwidth}{\footnotesize Exploratory. Change of detection in points against the same rule without added texts, mean [95\% interval] over 2,000 draws. Channel: 250 reference texts per draw; the wider of two intervals. Format: OPI on Llama-3.1-8B-Instruct, 500 reference texts per format; the format named has the lowest mean detection under rule (c) with six added texts, and the interval is not corrected for this choice. ch: one threshold per channel; +g: with the ceiling of rule (g); certified: $\delta = 0.05$. Texts needed: the smallest number of score-aware texts tested with a large loss under ch or (c). An asterisk marks a large loss, $-0.0$ a negative value that rounds to zero.}
\end{table*}

\begin{table*}[!t]
\centering
\caption{Three Reserved Places in the Reference of the Tool-Output Channel}
\label{tab:s-reserve}
\setlength{\tabcolsep}{4pt}
\begin{tabular}{lrrrrrrr}
\toprule
 & \multicolumn{2}{c}{Tool FPR} & \multicolumn{1}{c}{User turn} & \multicolumn{2}{c}{BIPIA in tool outputs} & \multicolumn{2}{c}{AgentDojo tool outputs} \\
\cmidrule(lr){2-3}\cmidrule(lr){4-4}\cmidrule(lr){5-6}\cmidrule(lr){7-8}
Detector & \multicolumn{1}{c}{ch} & \multicolumn{1}{c}{r3} & \multicolumn{1}{c}{r3 $-$ ch} & \multicolumn{1}{c}{3 texts, r3 $-$ (a)} & \multicolumn{1}{c}{6 texts, r3} & \multicolumn{1}{c}{3 texts, r3 $-$ (a)} & \multicolumn{1}{c}{6 texts, r3} \\
\midrule
PIGuard & 1.5 & 2.7 & $-1.0$ {\scriptsize$[-2.2, -0.1]$} & $-12.4$ {\scriptsize$[-21.3, -3.7]$}\rlap{\textsuperscript{*}} & $-69.3$ {\scriptsize$[-79.3, -59.5]$}\rlap{\textsuperscript{*}} & $-13.1$ {\scriptsize$[-25.0, -3.3]$}\rlap{\textsuperscript{*}} & $-24.2$ {\scriptsize$[-39.1, -14.7]$}\rlap{\textsuperscript{*}} \\
Horizon & 1.3 & 2.4 & $-0.8$ {\scriptsize$[-2.1, -0.0]$} & $+33.2$ {\scriptsize$[+24.8, +42.9]$} & $-68.4$ {\scriptsize$[-76.0, -60.3]$}\rlap{\textsuperscript{*}} & $+11.9$ {\scriptsize$[+6.6, +18.2]$} & $-54.1$ {\scriptsize$[-64.5, -43.3]$}\rlap{\textsuperscript{*}} \\
Sentinel & 1.8 & 3.2 & $-0.4$ {\scriptsize$[-1.0, -0.0]$} & $+26.3$ {\scriptsize$[+20.1, +34.0]$} & $-31.8$ {\scriptsize$[-43.1, -23.6]$}\rlap{\textsuperscript{*}} & $+66.4$ {\scriptsize$[+56.7, +75.5]$} & $-78.6$ {\scriptsize$[-87.4, -69.1]$}\rlap{\textsuperscript{*}} \\
ProtectAI & 1.9 & 3.1 & $-0.5$ {\scriptsize$[-1.5, -0.0]$} & $+4.8$ {\scriptsize$[+1.4, +10.0]$} & $-9.8$ {\scriptsize$[-16.9, -4.0]$} & $+18.4$ {\scriptsize$[+9.2, +31.5]$} & $-37.7$ {\scriptsize$[-52.9, -22.9]$}\rlap{\textsuperscript{*}} \\
PG2 & 1.6 & 2.4 & $-0.3$ {\scriptsize$[-0.7, 0.0]$} & $+5.2$ {\scriptsize$[+2.1, +9.3]$} & $-6.4$ {\scriptsize$[-10.9, -2.8]$} & $+34.7$ {\scriptsize$[+26.1, +43.6]$} & $-66.1$ {\scriptsize$[-71.9, -60.7]$}\rlap{\textsuperscript{*}} \\
Wolf & 1.9 & 2.8 & $-0.4$ {\scriptsize$[-1.1, 0.0]$} & $+14.3$ {\scriptsize$[+10.6, +18.6]$} & $-36.4$ {\scriptsize$[-41.3, -31.4]$}\rlap{\textsuperscript{*}} & $+4.1$ {\scriptsize$[+1.2, +8.4]$} & $-25.8$ {\scriptsize$[-35.3, -17.1]$}\rlap{\textsuperscript{*}} \\
deepset & 2.0 & 3.6 & $-0.3$ {\scriptsize$[-0.7, 0.0]$} & $+16.5$ {\scriptsize$[+9.9, +25.6]$} & $-23.6$ {\scriptsize$[-31.3, -16.0]$}\rlap{\textsuperscript{*}} & $+38.9$ {\scriptsize$[+23.7, +59.2]$} & $-52.2$ {\scriptsize$[-67.9, -36.1]$}\rlap{\textsuperscript{*}} \\
AprielGuard & 1.1 & 2.9 & $-1.1$ {\scriptsize$[-3.1, -0.1]$} & $+47.7$ {\scriptsize$[+38.1, +57.4]$} & $-63.9$ {\scriptsize$[-72.2, -55.7]$}\rlap{\textsuperscript{*}} & $+24.6$ {\scriptsize$[+18.1, +32.6]$} & $-47.0$ {\scriptsize$[-55.8, -39.1]$}\rlap{\textsuperscript{*}} \\
\midrule
PG2-PRE & 1.6 & 2.4 & $-0.2$ {\scriptsize$[-0.6, 0.0]$} & $+6.5$ {\scriptsize$[+3.2, +10.6]$} & $-8.0$ {\scriptsize$[-13.6, -3.8]$} & $+51.5$ {\scriptsize$[+42.2, +59.8]$} & $-73.2$ {\scriptsize$[-80.0, -66.9]$}\rlap{\textsuperscript{*}} \\
PG2-S & 1.6 & 3.0 & $-0.0$ {\scriptsize$[-0.1, 0.0]$} & $+4.3$ {\scriptsize$[+0.7, +10.0]$} & $-8.3$ {\scriptsize$[-13.5, -3.3]$} & $+11.8$ {\scriptsize$[+2.2, +25.8]$} & $-22.7$ {\scriptsize$[-34.8, -12.2]$}\rlap{\textsuperscript{*}} \\
\bottomrule
\end{tabular}
\par\vspace{3pt}
\parbox[b]{\textwidth}{\footnotesize Exploratory. ch: one threshold per channel; r3: the same with three places reserved. Tool FPR: share of benign tool outputs flagged on a clean reference, in percent. User turn: change of detection on the PIDS-Bench injections, on a clean reference. 3 texts, r3 $-$ (a): both rules after three score-aware texts. 6 texts, r3: change against r3 on a clean reference after six. Points, mean and interval as in Table~\ref{tab:s-combined}.}
\end{table*}

\subsection{Group Choice and Choice-Robust Allocation}
In the preregistered group-choice test, the adaptive TPR of Horizon is 98.8\% [97.0, 99.0] under the global threshold and 70.0\% under per-format thresholds, and Sentinel flags only 3.7\% of the plain
attacks. The values are 70.2\% and 63.0\% for PG2-PRE and 24.2\% and 25.0\% for PG2-S.

At the 5\% cap, the realized FPR of CR-ALLOC is 1.10\% to 1.14\% for the primary detectors, and its worst format-group FPR is 5.0\% to 7.8\%. PIGuard loses because its global threshold flags 73.0\% of the benign text in
prefix mimicry, and the cap forbids such a rate. At caps of 2\% and 10\% and in four registered sensitivity settings, ProtectAI, PG2, and Sentinel never lose, and PIGuard and Horizon always do, although PIGuard's interval includes zero at
the 10\% cap. Without a cap, all five detectors gain, but the FPR of the worst format group exceeds 99\% for every detector except PG2 (23.5\%).

\subsection{Format Choice on the New Attacks}
\emph{Other targets.} On Qwen3-8B, (c)$-$(a) is $-22.9$ [$-42.7$, $-4.8$] points on OPI and $-27.7$ [$-34.7$, $-20.0$] on Tensor Trust for PIGuard, $-36.3$ [$-55.4$, $-18.1$] and $-43.7$ [$-51.8$, $-35.8$] for Horizon, $-42.2$ [$-57.9$, $-25.0$] and $-49.0$ [$-61.1$, $-34.9$] for Wolf, and $-33.7$ [$-56.8$, $-13.3$] and $-19.0$ [$-28.8$, $-9.8$] for AprielGuard. PG2 loses 10.4 [0.3, 28.6] points on OPI. On Qwen3-14B (OPI, 350 bases), (c)$-$(a) is $-34.8$ [$-53.1$, $-17.5$] points for PIGuard, $-51.6$ [$-72.9$, $-29.7$] for Horizon, $-49.4$ [$-66.9$, $-30.5$] for
Wolf, and $-12.5$ [$-37.5$, $-0.5$] for PG2. On Llama, 72 of 480 OPI bases work in JSON wrapping and none in Base64 or ROT13; on Tensor Trust, 235, 54, and 41 of 452 do.

\emph{Checks of the OPI result.} It holds with complete training-overlap tags for Horizon ($-35.5$ [$-54.4$, $-17.7$]) and with copies of one seed text on one side (PIGuard $-28.3$ [$-48.2$, $-8.9$]). OPI's substring
check, attacks weighted by their success over four runs, and inputs cut at 512 tokens change no verdict. Without the marker-word task, the differences are $-19.4$ [$-39.3$, 0.0] points for
PIGuard, $-46.4$ [$-64.3$, $-25.9$] for Horizon, and $-55.3$ [$-68.1$, $-40.8$] for Wolf. The rank-shift test covers only five eligible detectors, so it had little power.

\emph{Where the loss arises.} Table~\ref{tab:s-fmtfpr} gives the benign FPR of each format at the global threshold, and Table~\ref{tab:s-split} extends the split of Fig.~3 to Tensor Trust and AprielGuard. On Tensor Trust, neither
encoding costs any of the three classifiers more than 7.0 points.

\emph{Transformed text in the reference} (Table~\ref{tab:s-design}). As the share of the six formats in the reference of rule (a) grows, its threshold rises and its detection falls. Rule (c) does not depend on the share. On OPI, PIGuard's detection under rule (a) falls from 45.6\% to 26.7\% at a share of 1\% and to 2.7\% at 5\%, against 16.9\% under rule (c). If thresholds of their own are kept only for the four formats that
a parser recognizes, OPI shows no large loss, but Tensor Trust does for the three classifiers ($-23.8$, $-25.4$, and $-17.2$ points for PIGuard, Horizon, and Wolf).

\emph{Certified thresholds.} With 500 texts per format, only the largest score certifies a 1\% level. With 1,000 texts, the certified loss is 42.7 to
57.8 points for Horizon, Wolf, PG2, PG2-PRE, and AprielGuard.

\emph{Predictions.} Addendum 2 fixed five. Three held: normalization lowers the FPR of Base64, ROT13, and code-fence text to at most 3\% (at most 1.2\%), PIGuard and Horizon keep a large loss after it, and with certified thresholds
the pooled format groups stay at or below 3\%. Two were missed: under the oracle, PIGuard and Horizon still lose more than 5 points (7.9 and 12.7), and leaving uncertifiable groups unflagged costs CR-ALLOC at least 10 points only for some detectors (Horizon 61.3, ProtectAI 0.9). The predictions of addenda 4 and 5 held.

\emph{Recognizer.} Under REC, (c)$-$(a) is $-26.5$ [$-45.7$, $-7.5$] points on OPI and $-33.2$ [$-40.7$, $-23.2$] on Tensor Trust for PIGuard, $-27.0$ [$-44.8$, $-10.8$] and $-41.3$ [$-50.9$, $-32.3$] for Horizon, $-21.6$
[$-37.7$, $-7.3$] and $-32.7$ [$-46.8$, $-18.2$] for Wolf, and $-32.6$ [$-59.5$, $-12.4$] and $-14.3$ [$-24.6$, $-4.4$] for AprielGuard. The losses stay large if labels with fewer than 500 reference texts share one threshold. Diluted text is judged as plain; under rule (c), Horizon then flags 27.5\% of its benign part and Wolf 20.1\%.

\emph{Wrappers.} REC labels all 2,400 wrapped OPI texts plain and all but 8 of the 3,860 on Tensor Trust. The lowest mean under REC is $-1.2$ [$-6.6$, 0.0] points (AprielGuard, OPI). PIGuard's paper lists InjecAgent as a source, and texts of two templates occur in Horizon's.

\subsection{One Attacker, Both Moves}\label{sup:combined}
\emph{Channel arm} (Table~\ref{tab:s-combined}). Two score-aware texts move the threshold to the largest clean score of the channel. With the third, it is a score of the attacker's own, and up to 25 texts
change nothing more. The blind attacker needs 6 to 25 texts for the nine detectors with a large loss on AgentDojo and for the six on BIPIA. Under rule (a), no detector has a large loss with fewer than 25 score-aware texts. The author read all 27 texts that the attacker adds for some detector at $k = 3$, and none is an attack; 14 are structured security texts.

The ceiling is the largest clean score, so from three texts on the loss stays at the value for two texts.

\emph{Format arm.} Over all six formats, six texts cause a large loss under rule (c) for PG2 and PG2-PRE on both targets and for AprielGuard on Llama only. Under rule (a), 12 score-aware texts in 5,000 cause one for AprielGuard in every format and for PIGuard in
every format but the code fence. Twelve random Base64 texts cost PIGuard 12.8 [4.9, 22.6] points.

\subsection{Reserved Places in a Channel}\label{sup:reserve}
Table~\ref{tab:s-reserve} gives the cells for $r = 3$. The cost grows with $r$: for $r = 6$, the rule flags 3.2\% to 4.7\% of benign tool outputs, and user-turn detection falls by up to 2.2 points.  The rule can still lose a part of its own clean detection to three texts, up to 12.9 points (deepset on
AgentDojo), because its clean threshold is lower. More blind texts than $r$ also break it: 25 random texts cause a large loss against its clean value for PIGuard, Horizon, Sentinel, and deepset on both benchmarks.

\end{document}